\documentclass[aps,english,prb,floatfix,amsmath,superscriptaddress,tightenlines,twocolumn]{revtex4-2}

\usepackage{amsmath}
\usepackage{amssymb}
\usepackage{amsthm}
\usepackage{amsfonts}

\usepackage{graphicx,color,framed}
\usepackage{hyperref}
\usepackage{times}
\usepackage{enumerate}
\usepackage{lipsum}
\usepackage{slashed}
\usepackage{url}
\usepackage{comment}
\usepackage{bbm}
\usepackage{nicematrix}

\usepackage[caption=false]{subfig}

\usepackage{tikz}
\usetikzlibrary{shapes.geometric}
\usetikzlibrary{arrows.meta,positioning}
\usetikzlibrary{decorations.markings}
\usetikzlibrary{calc}
\usetikzlibrary{decorations.pathreplacing}
\usepackage{tikz-3dplot}

\hypersetup{
    colorlinks=true, 
    linktoc=all,     
    linkcolor=blue,  
}

\newcommand{\<}{\langle}
\renewcommand{\>}{\rangle}
\newcommand{\Tr}{\operatorname{Tr}}
\newcommand{\id}{\mathbbm{1}}
\newcommand{\rpsileft}{\<\Psi^{\otimes n}|}
\newcommand{\rpsiright}{|\Psi^{\otimes n}\>}

\newcommand{\vp}{\Vec{\pi}}

\newcommand{\wo}{\omega(\vp;\Psi)}
\newcommand{\woperms}[3]{\omega(#1,#2,#3;\Psi)}

\newcommand{\wf}{\omega(f;\Psi)}

\newcommand{\norm}[1]{\left|\left|#1\right|\right|}
\newcommand{\pn}{P^{\oplus n}}

\newcommand{\rp}[1]{\overline{#1}^{_P}}
\newcommand{\rpp}[1]{\overline{#1}^{_{P'}}}
\newcommand{\mo}{M_{\vp}}
\newcommand{\rmo}{\rp{M}_{\vp}}
\newcommand{\mh}{M^h_{\vp}}

\newcommand{\mf}{M_f}
\newcommand{\rmf}{\rp{M}_f}
\newcommand{\mft}{M_{F}}
\newcommand{\rmft}{\rp{M}_{F}}
\newcommand{\rmphi}{\rp{M}_{\vp,\Phi}}

\newcommand{\permmat}[1]{\pi_{#1}}
\newcommand{\permmathat}[1]{\hat{\pi}_{#1}}
\newcommand{\pa}{\permmat{a}}
\newcommand{\pb}{\permmat{b}}
\newcommand{\pc}{\permmat{c}}
\newcommand{\px}{\permmat{x}}
\newcommand{\py}{\permmat{y}}
\newcommand{\pz}{\permmat{z}}
\newcommand{\expval}{\Sigma(\vp;\Psi)}
\newcommand{\expvalperms}[3]{\Sigma(#1,#2,#3;\Psi)}
\renewcommand{\r}{\mathbf{r}}
\newcommand{\ro}{\r_0}
\newcommand{\drt}{\Delta_{(\ro,t)}}

\newcommand{\tr}{\operatorname{tr}_{\ro}}

\newcommand{\gln}{\operatorname{GL}_n(\mathbb{R})}

\newcommand{\tripartition}[3]{
\tikz[baseline=-0.5ex,scale=0.2]{
  \useasboundingbox (-.75,-.75) rectangle (.75,.75);
  \draw (0,0) -- (90:.75);
  \draw (0,0) -- (210:.75);
  \draw (0,0) -- (330:.75);
  \node at (145:0.6) {\tiny #1};
  \node at (275:0.55) {\tiny #2};
  \node at (30:0.6) {\tiny #3};
}
}
\newcommand{\mtrip}{M_{\tripartition{A}{B}{C}}}

\newcommand{\jg}[1]{\textcolor{red}{#1}}

\newcommand{\bpm}{\begin{pmatrix}}
\newcommand{\epm}{\end{pmatrix}}

\begin{document}

\title{Replica probes of the chiral central charge in free fermion systems}

\author{Julian Gass}
\author{Michael Levin}
\affiliation{Leinweber Institute for Theoretical Physics, University of Chicago, Chicago, Illinois 60637,  USA}

\begin{abstract}
We study a family of entanglement probes defined by permuting \(n\) copies of a two-dimensional ground state \(\Psi\) in three regions \(A,B,C\) that partition a disk. Given a choice of signed replica permutations \(\pi_a,\pi_b,\pi_c\) in the three regions, we ask when the phase \(\omega\) of the corresponding expectation value is universal and what value it takes when it is universal. We answer both questions in the case when one restricts to ground states of gapped, non-interacting fermion Hamiltonians. We show that a necessary and sufficient condition for \(\omega\) to be well-defined and universal is that the replica expectation value be strictly positive for every pure tripartite Gaussian state localized near any one of the four trijunctions. 
We further show that, when this condition is satisfied, \(\omega\) takes the universal value \(e^{2i\alpha c_-}\) in the limit of large \(A,B,C\), where \(c_-\) is the chiral central charge of \(\Psi\) and \(\alpha\) is a geometric phase given by a Wess-Zumino integral that depends only on the three signed permutations. 
\end{abstract}

\maketitle

\section{Introduction}


A basic problem in the theory of gapped phases of matter is to find probes that extract universal topological quantities from the entanglement structure of a ground state wave function~\cite{kitaevpreskill2006,levinwen2006,Kim_2022one,Kim_2022two}. In addition to their conceptual significance, such entanglement probes may be useful in numerical studies or experiments.

\begin{figure}[t]
    \centering
    \resizebox{0.15\textwidth}{!}{\begin{tikzpicture}
    \colorlet{bgcolor}{gray!50}    
    \colorlet{linecolor}{black}
    
    \foreach \i in {0,1,...,11} {
        \foreach \j in {0,1,...,11} {
            \pgfmathsetmacro\x{-2.2 + \i * 0.4}
            \pgfmathsetmacro\y{-2.2 + \j * 0.4}
            \fill[bgcolor] (\x,\y) circle (2pt); 
        }
    }
    
    \draw[linecolor,line width=2pt] (0,0) circle (2);
    \foreach \angle in {90, 210, 330} {
        \draw[linecolor,line width=2pt] (0,0) -- (\angle:2);
    }
    \node[linecolor,scale=1.5] at (150:1) {\huge\sffamily $A$};
    \node[linecolor,scale=1.5] at (270:1) {\huge\sffamily $B$};
    \node[linecolor,scale=1.5] at (30:1) {\huge\sffamily $C$};
\end{tikzpicture}}
    \caption{Geometry used in the definition of $\woperms{\pa}{\pb}{\pc}$ in equations \eqref{replica_def} and \eqref{expectationvalue}.}
    \label{fig:ABC_geometry}
\end{figure}
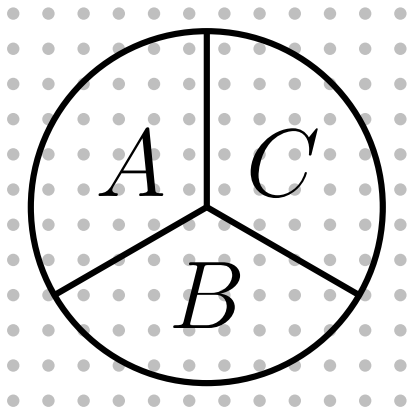

Recently it has become clear that a powerful way to construct entanglement probes for two-dimensional systems is to consider multiple copies or \emph{replicas} of a ground state~\cite{Liu2025, sheffer2026,Gass_2026}.
Let $\Psi$ be a gapped quantum many-body state defined on an infinite 2D lattice, and take $A, B, C$ to be three large non-overlapping subsets of the lattice, arranged as in Fig.~\ref{fig:ABC_geometry}. For $n$ copies of $\Psi$, we obtain a family of entanglement probes $\omega(\Psi)$ parameterized by three operators $\pa,\pb,\pc$ that permute the degrees of freedom between the $n$ replicas. Explicitly, these probes are defined as the phase\footnote{If $\rpsileft \permmathat{a,A}\permmathat{b,B}\permmathat{c,C} \rpsiright = 0$ then $\omega(\Psi)$ is not well-defined. However, we expect that generically $\rpsileft \permmathat{a,A}\permmathat{b,B}\permmathat{c,C} \rpsiright \neq 0$.}
\begin{equation}
    \woperms{\pa}{\pb}{\pc} = \frac{\expvalperms{\pa}{\pb}{\pc}}{|\expvalperms{\pa}{\pb}{\pc}|},
\label{replica_def}
\end{equation}
where
\begin{equation}
    \expvalperms{\pa}{\pb}{\pc}=\rpsileft \permmathat{a,A}\permmathat{b,B}\permmathat{c,C} \rpsiright,
    \label{expectationvalue}
\end{equation}
and where $\permmathat{x,R}$ is an on-site many-body operator that implements the replica permutation $\px$ in region $R$. For a bosonic lattice, the $\px$ are represented by permutations in $S_n$, while for a fermionic lattice they can be represented by \emph{signed} permutation matrices. The reason for this additional sign structure is that fermionic replica permutations can act with fermion parity symmetry on each replica in addition to the usual permutation action (see Eq.~(\ref{fermi_perm_def}) below for a precise definition of $\permmathat{x}$ in the fermionic case). We note that the replica probes in (\ref{replica_def}) are a direct generalization of the one-dimensional replica order parameters for symmetry-protected topological phases introduced in Refs.~\cite{Haegeman_2012, Pollmann_2012}. 

Notable examples of replica probes of the form \eqref{replica_def} include  the ``lens space multi-entropy'' $\Phi_r/|\Phi_r|$~\cite{sheffer2025, sheffer2026}, which is a bosonic replica probe, and the ``Renyi modular commutator'' $\omega_{m,n}$, which defines both a bosonic and a fermionic replica probe~\cite{sheffer2026, Gass_2026}. These probes have been conjectured to take constant, universal values throughout each gapped 2D phase, with the exception of fine-tuned states where they can take on ``spurious'' values~\cite{Gass_2024}. More specifically, the Renyi modular commutator is conjectured to be a simple function of the chiral central charge $c_-$ of $\Psi$~\cite{sheffer2026, Gass_2026}, while the lens space multi-entropy is conjectured to be a function of the chiral central charge and the anyon excitations associated with $\Psi$~\cite{sheffer2026}.

Moving beyond these examples, our understanding of replica probes is more limited. Two important questions remain unanswered in general: first, which combinations of permutations $\pa, \pb, \pc$ lead to replica probes $\woperms{\pa}{\pb}{\pc}$ that are universal within each gapped phase, and second, what value do these probes take when they are universal? For the first question, certain positivity properties have been proposed as \emph{necessary} conditions for replica probes to be universal, but it is not clear if they are \emph{sufficient}~\cite{sheffer2026positivity,sohal2026}. For the second question, field theory methods have been developed to compute replica probes~\cite{sheffer2026,delzotto2026,DelZotto2026PL,Zang2026}, but these methods only apply in some cases\footnote{In particular, the methods of Ref.~\cite{sheffer2025, sheffer2026} only apply to bosonic replica probes that can be interpreted as partition functions on a $3$-manifold.} and they do not fully fix the dependence of $\omega$ on $c_-$ due to the framing anomaly~\cite{Witten1989}.

In this paper, we make progress on these questions by answering them in the case where $\Psi$ is the ground state of a gapped, non-interacting fermion Hamiltonian. Though this is a special case, it is an important one since non-interacting fermion systems can have a nonzero chiral central charge $c_-$, and therefore can give insight into the most subtle contribution to replica probes.

We report two main results in this work. Our first result is a necessary and sufficient condition on $\pa, \pb, \pc$ for the corresponding replica probe $\woperms{\pa}{\pb}{\pc}$ to be well-defined and universal for gapped non-interacting fermion ground states. This property is defined in Eq.~(\ref{gaussian-positivity}) below and we will refer to it as the ``Gaussian $3$-positivity'' condition.

Our second result is that we find an explicit formula for $\woperms{\pa}{\pb}{\pc}$ for any triplet $\pa, \pb, \pc$ that obeys the Gaussian $3$-positivity condition (\ref{gaussian-positivity}). We show that, for any gapped non-interacting fermion ground state $|\Psi\>$, the replica probe $\woperms{\pa}{\pb}{\pc}$ takes a universal value in the limit of large $A, B, C$ of the form
\begin{equation}
\woperms{\pa}{\pb}{\pc}=e^{2i \alpha(\pa,\pb,\pc) c_-},
\label{WZ_sharp}
\end{equation}
where $c_-$ is the chiral central charge of $\Psi$ and where $\alpha(\pa, \pb, \pc)$ is a phase (defined modulo  $2\pi$) that depends only on the three signed permutations. Here, $\alpha$ can be interpreted as the phase of the replica probe $\omega$ for a $p+ip$ superconductor with $c_- =  1/2$. 

Given previously known formulas for replica probes~\cite{sheffer2026, Gass_2026,Zang2026}, one might expect that $\alpha(\pa, \pb, \pc)$ can be expressed in terms of algebraic properties of $\pa, \pb, \pc$, such as cycle lengths. However, our formula is quite different: we find that $\alpha$ is naturally written in terms of a Wess-Zumino \emph{integral}.

\begin{figure}
    \centering
    \resizebox{0.2\textwidth}{!}{
%
\begin{tikzpicture}
\tikzset{tet settings/.style={
  shade faces = false,          
  branching   = {a, b, c, 1},   
  viewpoint   = {15}{20},       
  face color  = blue!70!cyan!80!black,
  tet unit    = 0.6cm,          
}}
\def\tetVertices{%
  \tetVertex{1}{ 0  }{ 0    }{ 1.837}{\large$\mathbbm{1}$}
  \tetVertex{a}{-1.5}{ 0.866}{-0.612}{\large$\pi^a$}
  \tetVertex{b}{ 0  }{-1.732}{-0.612}{\large$\pi^b$}
  \tetVertex{c}{ 1.5}{ 0.866}{-0.612}{\large$\pi^c$}}
\tikzset{
  tet outline/.style        = {line width=.8pt, line cap=round},  
  tet inner edge/.style     = {line width=.7pt, line cap=round},  
  tet hidden edge/.style    = {line width=.6pt, line cap=round,
                               dash pattern=on 2.4pt off 1.8pt},
  tet arrow/.style          = {},              
  tet hidden arrow/.style   = {fill=black!55},
  tet front face/.style     = {fill opacity=.65},
  tet back face/.style      = {fill opacity=.4},
  tet vertex/.style         = {circle, fill, inner sep=0pt, minimum size=3pt},
  tet visible vertex/.style = {},
  tet hidden vertex/.style  = {fill=black!45},
  tet label/.style          = {inner sep=1.5pt},
}
\newif\iftetshade
\tikzset{
  shade faces/.is if     = tetshade,
  shade faces/.default   = true,
  branching/.store in    = \tetOrder,
  viewpoint/.code 2 args = {\def\tetAzim{#1}\def\tetElev{#2}},
  face color/.code       = {\colorlet{tetColor}{#1}},
  tet unit/.store in     = \tetUnit,
  branching = {}, viewpoint = {15}{20}, face color = blue, tet unit = 0.6cm,
  tet projection/.style  = {
    x = {({ cos(\tetAzim)*\tetUnit}, {-sin(\tetAzim)*sin(\tetElev)*\tetUnit})},
    y = {({ sin(\tetAzim)*\tetUnit}, { cos(\tetAzim)*sin(\tetElev)*\tetUnit})},
    z = {(0pt, {cos(\tetElev)*\tetUnit})}},
}
\newcommand\tetVertex[6][]{%
  \expandafter\def\csname tetA#2\endcsname{#1}%
  \expandafter\def\csname tetX#2\endcsname{#3}%
  \expandafter\def\csname tetY#2\endcsname{#4}%
  \expandafter\def\csname tetZ#2\endcsname{#5}%
  \expandafter\def\csname tetL#2\endcsname{#6}%
  \expandafter\def\csname tetRank#2\endcsname{0}}
\newcommand\tetC[2]{\csname tet#1#2\endcsname}  
\pgfkeys{
  /tet/order/.unknown/.code = {\edef\tetr{\the\numexpr\tetr+1\relax}%
    \edef\tetx{\noexpand\pgfkeys{/tet/rank/.cd,\pgfkeyscurrentname}}\tetx},
  /tet/rank/.unknown/.code  = {%
    \expandafter\let\csname tetRank\pgfkeyscurrentname\endcsname\tetr},
}
%
\newcommand\tetFace[4]{%
  \pgfmathsetmacro\tetux{(\tetC X#3)-(\tetC X#2)}%
  \pgfmathsetmacro\tetuy{(\tetC Y#3)-(\tetC Y#2)}%
  \pgfmathsetmacro\tetuz{(\tetC Z#3)-(\tetC Z#2)}%
  \pgfmathsetmacro\tetvx{(\tetC X#4)-(\tetC X#2)}%
  \pgfmathsetmacro\tetvy{(\tetC Y#4)-(\tetC Y#2)}%
  \pgfmathsetmacro\tetvz{(\tetC Z#4)-(\tetC Z#2)}%
  \pgfmathsetmacro\tetnx{(\tetuy)*(\tetvz)-(\tetuz)*(\tetvy)}%
  \pgfmathsetmacro\tetny{(\tetuz)*(\tetvx)-(\tetux)*(\tetvz)}%
  \pgfmathsetmacro\tetnz{(\tetux)*(\tetvy)-(\tetuy)*(\tetvx)}%
  \pgfmathsetmacro\tets{sign( (\tetnx)*((\tetC X#2)-(\tetC X#1))
                            + (\tetny)*((\tetC Y#2)-(\tetC Y#1))
                            + (\tetnz)*((\tetC Z#2)-(\tetC Z#1)) )
     / sqrt((\tetnx)*(\tetnx)+(\tetny)*(\tetny)+(\tetnz)*(\tetnz))}%
  \pgfmathsetmacro\tetnx{(\tets)*(\tetnx)}%
  \pgfmathsetmacro\tetny{(\tets)*(\tetny)}%
  \pgfmathsetmacro\tetnz{(\tets)*(\tetnz)}%
  \pgfmathtruncatemacro\tetfront{(\tetnx)*(\tetDx)+(\tetny)*(\tetDy)+(\tetnz)*(\tetDz) > 0}%
  \pgfmathtruncatemacro\tetpct{round(100*(\tetAmbient + (1-\tetAmbient)*max(0,
      (2*\tetfront-1)*((\tetnx)*(\tetLx)+(\tetny)*(\tetLy)+(\tetnz)*(\tetLz)))))}%
  \expandafter\let\csname tetFront#1\endcsname\tetfront
  \colorlet{tetFace#1}{tetLight!\tetpct!tetDark}%
}
%
\newcommand\tetArrow[3]{%
  \edef\tetri{\tetC{Rank}{#1}}\edef\tetrj{\tetC{Rank}{#2}}%
  \ifnum\numexpr\tetri*\tetrj\relax>0
    \ifnum\tetri<\tetrj \tetArrowhead{#1}{#2}{#3}\fi
    \ifnum\tetri>\tetrj \tetArrowhead{#2}{#1}{#3}\fi
  \fi}
\newcommand\tetArrowhead[3]{
  \pgfmathanglebetweenpoints{\pgfpointanchor{tet#1}{center}}{\pgfpointanchor{tet#2}{center}}%
  \let\tetarrowangle\pgfmathresult
  \begin{scope}[shift={(barycentric cs:tet#1=1,tet#2=1)}, rotate=\tetarrowangle, #3]
    \fill (2.6pt,0pt) -- (-2.2pt,2.1pt) -- (-1pt,0pt) -- (-2.2pt,-2.1pt) -- cycle;
  \end{scope}}
\newcommand\tetrahedron[1][]{%
\begin{scope}[#1, tet projection]
  \tetVertices
  \pgfmathsetmacro\tetDx{ cos(\tetElev)*sin(\tetAzim)}%
  \pgfmathsetmacro\tetDy{-cos(\tetElev)*cos(\tetAzim)}%
  \pgfmathsetmacro\tetDz{ sin(\tetElev)}%
  \pgfmathsetmacro\tetLx{-.6*cos(\tetAzim) - .5*sin(\tetElev)*sin(\tetAzim) + .62*(\tetDx)}%
  \pgfmathsetmacro\tetLy{-.6*sin(\tetAzim) + .5*sin(\tetElev)*cos(\tetAzim) + .62*(\tetDy)}%
  \pgfmathsetmacro\tetLz{ .5*cos(\tetElev) + .62*(\tetDz)}%
  \def\tetAmbient{.2}%
  \colorlet{tetLight}{tetColor!15!white}%
  \colorlet{tetDark}{tetColor!90!black}%
  \tetFace{1}{a}{b}{c}\tetFace{a}{1}{b}{c}\tetFace{b}{1}{a}{c}\tetFace{c}{1}{a}{b}%
  \def\tetr{0}%
  \edef\tetx{\noexpand\pgfkeys{/tet/order/.cd,\tetOrder}}\tetx
  \foreach \v in {1,a,b,c}
    \coordinate (tet\v) at (\tetC X\v, \tetC Y\v, \tetC Z\v);
  \iftetshade
    \foreach \k/\i/\j/\l in {1/a/b/c, a/1/b/c, b/1/a/c, c/1/a/b}{%
      \ifnum\tetC{Front}\k=0
        \fill[tet back face, fill=tetFace\k] (tet\i) -- (tet\j) -- (tet\l) -- cycle;
      \fi}
  \fi
  \foreach \i/\j/\k/\l in {1/a/b/c, 1/b/a/c, 1/c/a/b, a/b/1/c, a/c/1/b, b/c/1/a}{%
    \ifnum\numexpr\tetC{Front}\k+\tetC{Front}\l\relax=0
      \draw[tet hidden edge] (tet\i) -- (tet\j);
    \fi}
  \iftetshade
    \foreach \k/\i/\j/\l in {1/a/b/c, a/1/b/c, b/1/a/c, c/1/a/b}{%
      \ifnum\tetC{Front}\k=1
        \fill[tet front face, fill=tetFace\k] (tet\i) -- (tet\j) -- (tet\l) -- cycle;
      \fi}
  \fi
  \foreach \i/\j/\k/\l in {1/a/b/c, 1/b/a/c, 1/c/a/b, a/b/1/c, a/c/1/b, b/c/1/a}{%
    \ifcase\numexpr\tetC{Front}\k+\tetC{Front}\l\relax
    \or \draw[tet outline]    (tet\i) -- (tet\j); 
    \or \draw[tet inner edge] (tet\i) -- (tet\j); 
    \fi}
  \coordinate (tetM) at (barycentric cs:tet1=1,teta=1,tetb=1,tetc=1);
  \foreach \v in {1,a,b,c}{%
    \pgfmathanglebetweenpoints{\pgfpointanchor{tetM}{center}}{\pgfpointanchor{tet\v}{center}}%
    \edef\tetang{\tetC A\v}%
    \ifx\tetang\empty \let\tetang\pgfmathresult \fi
    \ifnum\numexpr\tetC{Front}{1}+\tetC{Front}{a}+\tetC{Front}{b}+\tetC{Front}{c}
                  -\tetC{Front}\v\relax=0
      \def\tetvstyle{tet hidden vertex}\else\def\tetvstyle{tet visible vertex}\fi
    \node[tet vertex, \tetvstyle, label={[tet label]\tetang:{\tetC L\v}}] at (tet\v) {};}
\end{scope}}
\tetrahedron[tet settings]
\end{tikzpicture}%
}
    \caption{Image of $g$ on $\partial\Delta$, the boundary faces of the tetrahedron. The four vertices of $\Delta$ are mapped to the permutations $\pa,\pb,\pc,\id$, and each face is mapped to the convex hull of the corresponding three-element subset of $\{\pa,\pb,\pc,\id\}$. 
    }
    \label{fig:tetrahedron}
\end{figure}
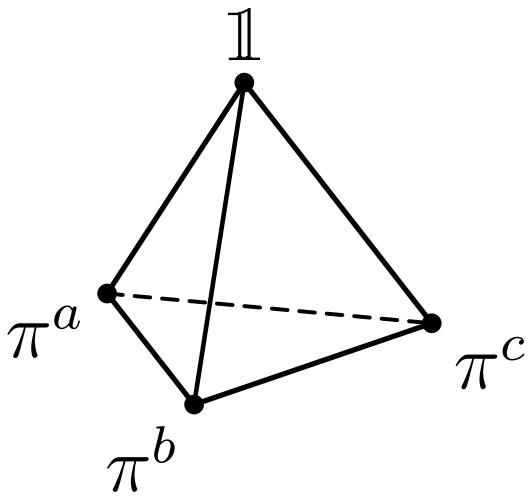

In the usual setting, a Wess-Zumino integral assigns a geometric phase, defined modulo $2\pi$, to a map from the sphere $S^2$ to a compact Lie group~\cite{DiFrancesco1997CFT}. This phase is computed by extending the map to the three-dimensional ball bounded by the sphere and integrating a suitable $3$-form over the ball. In our case, we take $S^2$ to be the boundary of a tetrahedron $\Delta$ (Fig.~\ref{fig:tetrahedron}) and the target space to be $\gln$, the group of invertible real $n\times n$ matrices. We define a map $g:\partial\Delta\to\gln$ by assigning the four signed permutation matrices $\pa,\pb,\pc,\id$ to the four vertices of the tetrahedron and interpolating linearly across each face.\footnote{To see that $g$ maps into $\gln$ note that the $3$-positivity condition (\ref{3-positivity_singleparticle}) guarantees that positive linear combinations of any three of $\pa, \pb, \pc, \id$ are invertible.} The phase $\alpha$ is then given by the Wess-Zumino integral
\begin{equation}
\alpha(\pa, \pb, \pc) = -\frac{1}{24\pi}\int_\Delta
\Tr[(\tilde g^{-1}d\tilde g)^{\wedge 3}],
\label{alpha_form}
\end{equation}
where $\tilde g:\Delta\to\mathrm{GL}_n(\mathbb{R})$ is any extension of $g$ to the interior of the tetrahedron. Importantly, different choices of extension can only shift the integral by multiples of $48 \pi^2$~\cite{Witten1984,moroianu2025}, so that $\alpha$ is well-defined modulo $2\pi$. Although it is not obvious from this expression, we show in Appendix~\ref{app:rationality} that $\alpha$ is always a \emph{rational} multiple of $2\pi$ for any $\omega$ obeying a certain ``$3$-reality'' condition that is necessary for $\omega$ to be a good invariant for \emph{interacting} ground states.  

This paper is organized as follows. In Sec.~\ref{sec:rp_measures}, we explain our setup and define the ``Gaussian $3$-positivity'' and ``interacting $3$-positivity'' conditions on replica probes. In Sec.~\ref{sec:derivation}, we derive our main results: we show that the Gaussian $3$-positivity property implies universality and we derive the formula (\ref{WZ_sharp}). In Sec.~\ref{sec:examples}, we apply our formula (\ref{WZ_sharp}) to several examples. Finally, in Sec.~\ref{sec:discussion}, we summarize our results and discuss future directions.

\section{Setup and definitions}
\label{sec:rp_measures}

\subsection{Setup and notation}

We consider an infinite two-dimensional lattice $\Lambda$ with fermion creation and annihilation operators $c_i^\dagger, c_i$ on each lattice site $i \in \Lambda$. We denote the corresponding creation and annihilation operators in the replica system by $(c_i^r)^\dagger, c_i^r$ where $r \in \{1, \dots, n\}$ runs over the replicas. These operators obey the standard anti-commutation relations:
\begin{equation}
    \{c^r_j,(c^{r'}_k)^\dagger\}=\delta_{jk}\delta_{rr'}, \quad \{c^r_j,c^{r'}_k\}  = 0.
\end{equation}

\subsection{Definition of $\hat{\pi}_R$}


We define the fermionic replica permutation operators $\hat{\pi}_R$ in Eq.~(\ref{expectationvalue}) as follows. Let $\pi$ be an $n \times n$ signed permutation matrix, i.e.~a matrix with exactly one nonzero element in each row and column, which is either $+1$ or $-1$. We define the corresponding replica permutation operator $\hat{\pi}_R$ by
\begin{align}
\hat{\pi}_R= \prod_{i \in R} \hat{\pi}_i
\end{align}
where each $\hat{\pi}_i$ permutes the $n$ replica sites associated with a single lattice site $i$. Each single-site operator $\hat{\pi}$ is then defined as the unique operator that fixes the vacuum state, i.e.~$\hat{\pi} |0\> = |0\>$, and acts on the fermionic creation operators as
\begin{equation}
    \hat{\pi}(c^r)^{\dagger}\hat{\pi}^{-1}=\sum_{r'} \pi_{r'r}(c^{r'})^{\dagger}.
    \label{fermi_perm_def}
\end{equation}
Here, we have dropped the $i$ subscript on $\hat{\pi}$ and $c^r$ for notational simplicity.

Combining the above convention for $\hat{\pi}_R$ with Eqs.~(\ref{replica_def})-(\ref{expectationvalue}) gives a complete and unambiguous definition of $\woperms{\pa}{\pb}{\pc}$.


\subsection{$3$-positivity conditions}

In order for a replica probe $\woperms{\pa}{\pb}{\pc}$ to be a good invariant, the signed permutation matrices $\pa, \pb, \pc$ must satisfy certain conditions. These conditions take a different form depending on whether we require $\woperms{\pa}{\pb}{\pc}$ to be an invariant for non-interacting fermion states, or we impose the stronger requirement that it is an invariant for interacting states.

We begin with the non-interacting case. We claim that a \emph{necessary} condition for $\woperms{\pa}{\pb}{\pc}$ to be well-defined and universal on gapped non-interacting fermion ground states is that the replica expectation value $\Sigma$ obeys
\begin{equation}
    \Sigma(\pa, \pb, \pc;\Psi_{XYZ})>0,
    \label{gaussian-positivity}
\end{equation}
for any pure tripartite Gaussian state $\Psi_{XYZ}$ that is supported on a finite number of sites in a triplet of regions $X, Y, Z \in \{A, B, C, D = (ABC)^c\}$. We call this property ``Gaussian $3$-positivity.'' Conveniently, we will show that there is a simple algebraic criterion (\ref{reality_condition}-\ref{invertibility_condition}) for determining whether a triplet of signed permutation matrices $\pi_a, \pi_b, \pi_c$ has this property. 

To see why the Gaussian $3$-positivity condition (\ref{gaussian-positivity}) is necessary, notice that if (\ref{gaussian-positivity}) does not hold, then either (i) there exists a Gaussian tripartite state $\Psi_{XYZ}$ where $\Sigma(\Psi_{XYZ})$ has a nontrivial phase, or (ii) there exists a Gaussian tripartite state $\Psi_{XYZ}$ where $\Sigma(\Psi_{XYZ}) = 0$. In case (i), $\woperms{\pa}{\pb}{\pc}$ is clearly non-universal since we can change its value by decorating with a decoupled few-body Gaussian state localized near the $XYZ$ trijunction. Likewise, in case (ii), decorating by the tripartite state $\Psi_{XYZ}$ can make $\Sigma(\Psi) = 0$, thus making $\woperms{\pa}{\pb}{\pc}$ ill-defined.

Although it is not obvious, we will show in Sec.~\ref{sec:universality} that Eq.~(\ref{gaussian-positivity}) is also \emph{sufficient} for 
$\woperms{\pa}{\pb}{\pc}$ to be well-defined and universal on non-interacting fermion ground states. Thus (\ref{gaussian-positivity}) is a necessary and sufficient condition for universality in the non-interacting case. This is one of the main results of this paper.

Moving on to the case of interacting fermions, we can write down a similar necessary condition for $\woperms{\pa}{\pb}{\pc}$ to be a good invariant, namely
\begin{equation}
    \Sigma(\pa, \pb, \pc;\Psi^{\text{int}}_{XYZ})>0,
    \label{int-3-positivity}
\end{equation}
for \emph{any} pure tripartite state $\Psi^{\text{int}}_{XYZ}$ that is supported on a finite number of sites in a triplet of regions $X, Y, Z \in \{A, B, C, D = (ABC)^c\}$ and has definite fermion parity. We call this property ``interacting $3$-positivity.'' 

As before, we can see that (\ref{int-3-positivity}) is \emph{necessary} because if this property fails then we can change the value of $\woperms{\pa}{\pb}{\pc}$ or make it ill-defined by decorating with tripartite states localized near the trijunctions. However, unlike in the non-interacting case, we do not know whether the interacting $3$-positivity condition is \emph{sufficient} for $\woperms{\pa}{\pb}{\pc}$ to be a good invariant in general.\footnote{An additional complication is that it is harder to define what we mean by a ``good invariant'' in this case, due to the existence of finely-tuned many-body systems with spurious replica probes.} We also do not have a simple algebraic test for determining whether $\pi_a, \pi_b, \pi_c$ has the interacting $3$-positivity property. 

Because we are lacking such a test, it is often convenient to consider the weaker ``interacting $3$-reality'' property which requires that $\Sigma(\pa, \pb, \pc;\Psi^{\text{int}}_{XYZ})$ is \emph{real} for all $\Psi^{\text{int}}_{XYZ}$. Clearly, this property is also necessary for $\woperms{\pa}{\pb}{\pc}$ to be a good invariant, and it has the advantage that it can be checked with a simple algebraic test (\ref{interacting_rc}).


\section{Derivation}
\label{sec:derivation}
We now derive our two main results: we show that if $\pa, \pb, \pc$ obey the Gaussian $3$-positivity condition (\ref{gaussian-positivity}) then (i) $\woperms{\pa}{\pb}{\pc}$ is well-defined and universal on gapped non-interacting fermion ground states and (ii) $\woperms{\pa}{\pb}{\pc}$ is given by the formula (\ref{WZ_sharp}). For simplicity, we present our derivation in the special case of number conserving (complex fermion) systems; we believe our methods and results can be generalized to Majorana fermion models with minimal difficulty. 

Our derivation of our formula (\ref{WZ_sharp}) proceeds in two steps. First, we show that Gaussian $3$-positivity allows us to smoothly interpolate between the replica permutations in regions $A, B, C, D$ without changing the phase of the probe. Second, we choose this smooth interpolation to vary slowly compared with the correlation length. In this limit, we can evaluate the phase using a gradient expansion. The leading nonvanishing term factorizes into a contribution determined by the Chern number of the ground state and a geometric contribution determined by the replica permutations. The latter is precisely the Wess–Zumino integral in (\ref{alpha_form}).

\subsection{Preliminaries}
\subsubsection{Single-particle expressions}
\label{sec:sing-part}
We begin by deriving a single-particle expression for $\wo$ (here and in the following, we will often use $\Vec{\pi}$ to abbreviate the triple $\pa,\pb,\pc$). To do this, recall that number conserving, non-interacting fermion
states $\Psi$ are fully characterized by their two-point correlation matrix $P$:
\begin{equation}
   \<\Psi|c_j^\dagger c_k|\Psi\>= P_{kj}.
   \label{pdefinition}
\end{equation}
Importantly, since $\Psi$ is pure, $P$ is also a projection: $P^2 = P$.

Also, recall that the correlation matrix $P$ provides a convenient formalism for computing expectation values of Gaussian operators. Let $\hat{O}$ be a Gaussian operator that leaves the replica vacuum invariant, i.e.~$\hat{O} |0\> = |0\>$, and acts on fermionic creation operators as $\hat{O}c_j^\dagger \hat{O}^{-1}=\sum_{k} O_{kj}c_k^\dagger$. Then
\begin{equation}
    \<\Psi|\hat{O}|\Psi\>=\det\left(\id-P+POP\right)
    \label{gaussian_determinant}
\end{equation}
(See Appendix B in \cite{Gass_2026} for a derivation of this formula.) 

With this formula, we are now ready to compute the expectation value (\ref{expectationvalue}). Note that for the replicated state $\rpsiright$, the two point correlations satisfy
\begin{equation}
    \rpsileft(c_j^r)^\dagger c_k^{r'}\rpsiright=P_{kj}\delta_{r,r'},
\end{equation}
so the correlation matrix is given by $P\otimes \id_n$, which we denote by $\pn$. At the same time, we can see from (\ref{fermi_perm_def}) that the replica permutation operators $\hat{\pi}_R$ are Gaussian, so we can use (\ref{gaussian_determinant}) to compute $\expval$:
\begin{equation}
    \begin{gathered}
        \expval=\det\bigl(\id-\pn+ \pn \mo \pn\bigr),\\
        M_{\pa,\pb,\pc}=\Pi_A\otimes \pa+\Pi_B\otimes \pb+\Pi_C\otimes \pc+\Pi_D\otimes \id_n,
    \end{gathered}
    \label{Mo_definition}
\end{equation}
where $\Pi_X$ is the spatial projector onto region $X$. As matrices of this form will appear often in the following sections, we introduce the shorthand 
\begin{equation}
    \rp{X}=\id-\pn+\pn X \pn.
\end{equation}
With this notation, the expectation value $\expval = \det\rmo$, and the expression for its phase is
\begin{equation}
    \wo=\frac{\det\rmo}{|\det\rmo|}.
    \label{sing_part_omega}
\end{equation}

\subsubsection{Quasidiagonal operators}
We are interested in the case where $|\Psi\>$ is the ground state of a gapped number conserving, non-interacting Hamiltonian of the form
\begin{equation}    \hat{H}=\sum_{j,k\in\Lambda}h_{jk}c_j^\dagger c_k,
\end{equation}
where $h$ is an infinite-dimensional, Hermitian matrix with finite-range hopping. In this case, since $\hat{H}$ is gapped, Eq.~\eqref{pdefinition} implies that the off-diagonal elements of $P$ decay exponentially in distance~\cite{Hastings2006}:
\begin{equation}
\label{quasidiagonal_p}
    |P_{jk}|\leq b e^{-|j-k|/\xi},
\end{equation}
for some $b,\xi>0$, where $\xi$ is the correlation length. We call matrices with exponential off-diagonal decay ``quasidiagonal." An immediate consequence of $P$ being quasidiagonal is that the matrix $\rmo$ is also quasidiagonal:
\begin{equation}
    \norm{\rmo\phantom{}_{,jk}}\leq b'e^{-|j-k|/\xi'}
\end{equation}
for some finite $b'>0$ and $\xi'>\xi$, where $\rmo\phantom{}_{,jk}$ is the restriction of $\rmo$ to the block corresponding to sites $j$ and $k$. More generally, we will make use of the following facts, for quasidiagonal matrices $A$ and $B$:
\begin{enumerate}
    \item[(i)] $A+B$ and $AB$ are quasidiagonal.
    \item[(ii)] If $A$ is boundedly invertible (meaning that its spectrum is bounded away from zero, so that $\norm{A^{-1}}<\infty$), then $A^{-1}$ is quasidiagonal.
    \item[(iii)] Bounded inverses depend locally on quasidiagonal operators: if $A_{jk}=B_{jk}$ for $j,k\in R$, and $A, B$ are boundedly invertible, then there exists $c,\gamma>0$ such that
    \begin{equation}
        \norm{(A^{-1}-B^{-1})_{jk}}\leq ce^{-\gamma d_{R^c}(j,k)},
    \end{equation}
    where 
    \begin{equation}
        d_{R^c}(j,k)=\max\{\operatorname{dist}(j,R^c),\operatorname{dist}(k,R^c)\}.
    \end{equation}
\end{enumerate}
See \cite{jaffard_1990} or Appendix A of \cite{Gass_2026} for a derivation of these facts. 

\subsubsection{Gaussian $3$-positivity}

We now rewrite the Gaussian $3$-positivity condition (\ref{gaussian-positivity}) in the single-particle language.

The first step is to note that, without loss of generality, we can assume that the tripartite state $\Psi_{XYZ}$ in (\ref{gaussian-positivity}) is number conserving. The reason we can restrict to the number conserving case is as follows: given a general (not necessarily number conserving) Gaussian $\Psi_{XYZ}$, we can always construct an associated number conserving Gaussian state by stacking two copies of $\Psi_{XYZ}$ and making an appropriate redefinition of $c, c^\dagger$. Therefore, as long as (\ref{gaussian-positivity}) holds in the number conserving case, we must have $\Sigma(\vp, \Psi_{XYZ})^2 > 0$, which implies that $\Sigma(\vp, \Psi_{XYZ})$ must be real and non-zero for every Gaussian $\Psi_{XYZ}$. In fact, since every finitely supported Gaussian state is continuously connected to a state $\Psi_X$ supported only in region $X$, which obeys $\Sigma(\vp, \Psi_X) = 1$, we conclude that $\Sigma(\vp, \Psi_{XYZ})$ must be strictly positive for every Gaussian $\Psi_{XYZ}$.

For the above reason, we are free to restrict to the case where $\Psi_{XYZ}$ is number conserving. Then using (\ref{Mo_definition}) we see that the Gaussian $3$-positivity condition (\ref{gaussian-positivity}) reduces to the requirement that for any $\px,\py,\pz\in\{\pa,\pb,\pc,\id\}$,
\begin{equation}
    \det\rpp{\Pi_X\otimes \px+\Pi_Y\otimes \py+\Pi_Z\otimes \pz}>0,
    \label{3-positivity_singleparticle}
\end{equation}
where $P'$ is any finite-dimensional projector and $\Pi_X,\Pi_Y,\Pi_Z$ are orthogonal projectors satisfying $\Pi_X+\Pi_Y+\Pi_Z=\id$. From Naimark's dilation theorem, one can show that this condition is equivalent to requiring that 
\begin{equation}
    \det N_{XYZ}=\det (\Tilde{X}\otimes \px+\Tilde{Y}\otimes \py+\Tilde{Z}\otimes \pz)>0,
    \label{naimark}
\end{equation}
for any positive semidefinite $\Tilde{X},\Tilde{Y},\Tilde{Z}$ that sum to the identity. 

Gaussian $3$-positivity can also be reformulated entirely in terms of the signed permutations $\px,\py,\pz$. To derive this alternative formulation, we need two results that we prove in Appendix~\ref{app:positivity_proofs}:
\begin{enumerate}
    \item \textit{Reality}: $\det N_{XYZ}$ is real for every choice of Hermitian $\Tilde{X},\Tilde{Y},\Tilde{Z}$ if and only if there exists a pair of orthogonal matrices $U,V$ that simultaneously transform each operator in $\{\px,\py,\pz\}$ to its transpose via
    \begin{equation}
        U \pi_{x,y,z} V^T = \pi_{x,y,z}^T.
        \label{reality_condition}
    \end{equation}
    \item \textit{Invertibility}: $\det N_{XYZ}$ is nonzero for every choice of positive semidefinite $\Tilde{X}, \Tilde{Y}, \Tilde{Z}$ that sum to the identity if and only if there exists a real invertible matrix $W$ such that 
    \begin{equation}
        W\pi_{x,y,z} + (W\pi_{x,y,z})^\dagger>0, 
        \label{invertibility_condition}
    \end{equation}
    where $A>0$ indicates that $A$ is positive definite.
\end{enumerate}
We claim that Gaussian $3$-positivity is equivalent to requiring that the reality and invertibility conditions (\ref{reality_condition})-(\ref{invertibility_condition}) hold for every triplet $\px,\py,\pz\in\{\pa,\pb,\pc,\id\}$. One direction is obvious: from (\ref{naimark}), it is clear that Gaussian $3$-positivity implies that $\det N_{XYZ}$ is both real and nonzero. As for the converse, note that  every $N_{XYZ}$ can be continuously connected to a matrix of the form $\id\otimes\px$, which has positive determinant.\footnote{To see that $\det\px>0$, note that equations \eqref{reality_condition} and \eqref{invertibility_condition} imply that $\det(t\px + (1-t)\id)$ must be real and nonzero for every $t\in[0,1]$.} Therefore, if the reality and invertibility conditions hold, then the determinant cannot change sign along the path, implying (\ref{naimark}).

An additional benefit of the above formulation of Gaussian $3$-positivity is that the invertibility condition (\ref{invertibility_condition}) gives us a lower bound on the singular values of $N_{XYZ}$:
\begin{equation}
    \norm{N_{XYZ}v}\geq \frac{\mu}{\norm{W}} \norm{v},
\end{equation}
where
\begin{equation}
    \mu=\min_{q=x,y,z} \lambda_{min} \bigg(\frac{W\pi_{x,y,z} + (W\pi_{x,y,z})^\dagger}{2}\bigg)
    \label{mu_def}
\end{equation}
and $\lambda_{min}$ denotes the minimum eigenvalue.
This lower bound will be important below because it implies that $N_{XYZ}$ is boundedly invertible. 

\subsection{Gaussian $3$-positivity implies universality}
\label{sec:universality}

As argued in Section \ref{sec:rp_measures}, Gaussian $3$-positivity is a necessary condition for $\wo$ to be well-defined and universal within a gapped non-interacting fermion phase. In this section, we argue that it is also \emph{sufficient} for universality. As mentioned earlier, we present our arguments for the case of charge conserving non-interacting fermion systems for simplicity.

To begin, recall from Eq.~(\ref{sing_part_omega}) that $\wo$ is the phase of $\det \rmo$. Therefore, our task is to prove that the phase of this determinant is universal. We accomplish this by decomposing $\rmo$ into a product of seven matrices:
\begin{equation}
    \rmo=\mtrip M_{A|B}M_{A|C}M_{B|C}M_AM_BM_C,
    \label{QD-decomposition}
\end{equation}
which we construct according to the following procedure. We first define
\begin{equation}
    M_A=\rp{M}_{\pa,\id,\id},\quad M_B=\rp{M}_{\id,\pb,\id}\quad M_C=\rp{M}_{\id,\id,\pc}.
\end{equation}
Note that $M_A, M_B, M_C$ are quasidiagonal, only differ from the identity near regions $A, B, C$, respectively, and are boundedly invertible due to the Gaussian $3$-positivity property. From properties (ii) and (iii) of quasidiagonal matrices, the inverses of these matrices are also quasidiagonal and have similar nontrivial supports. 
We then define 
\begin{equation}
    M_{A|B}=\rp{M}_{\pa,\pb,\id}(M_AM_B)^{-1},
\end{equation}
and define $M_{A|C}$ and $M_{B|C}$ similarly. Gaussian $3$-positivity again implies that these matrices are boundedly invertible, and quasidiagonality implies that $M_{X|Y}$ differs from the identity only near the boundary of regions $X$ and $Y$. Finally, we define
\begin{equation}
    \mtrip=\rmo (M_{A|B}M_{A|C}M_{B|C}M_AM_BM_C)^{-1},
    \label{mtrip_def}
\end{equation}
and by similar arguments one finds that $\mtrip$ differs from the identity only near the $A,B,C$ triple point. 

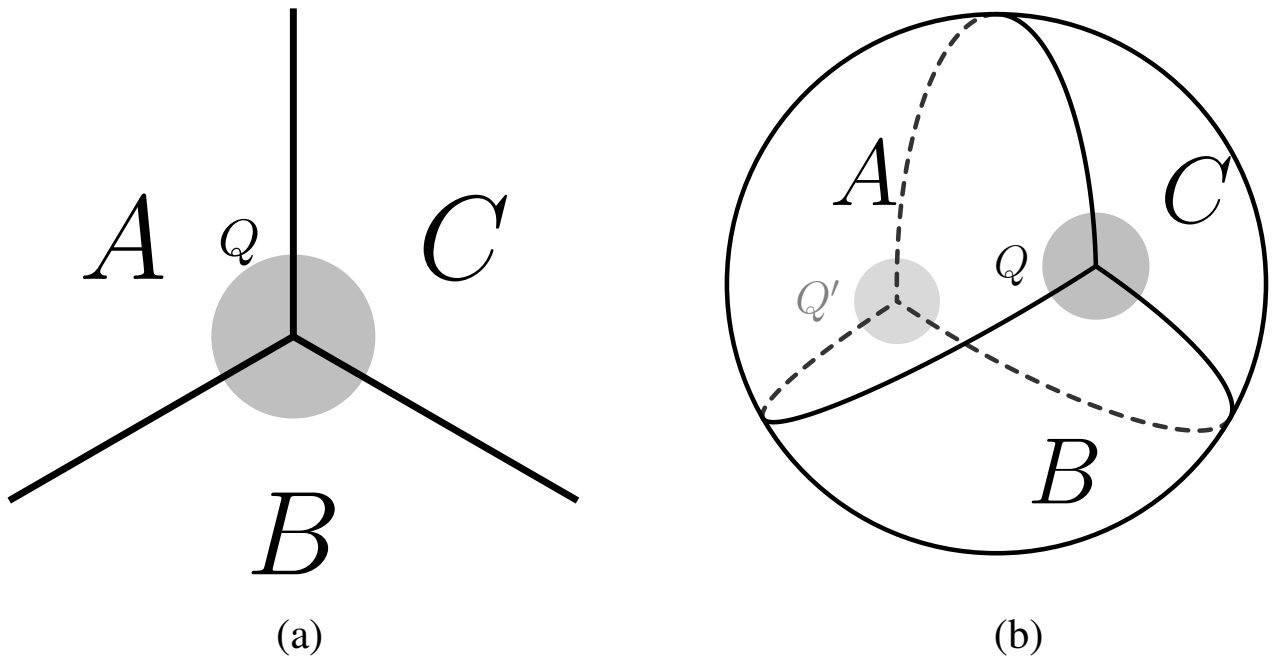
\begin{figure}
     \subfloat[\label{fig:triplepointABC}]{\resizebox{0.45\linewidth}{!}{\begin{tikzpicture}

    \colorlet{bgcolor}{gray!50}    
    \colorlet{linecolor}{black}     
    \fill[bgcolor] (0,0) circle (0.5);
    \node[] at (120:0.66) {$Q$};
    
    \foreach \angle in {90, 210, 330} {
        \draw[linecolor,very thick] (0,0) -- (\angle:2);
    }

    \node[linecolor] at (150:1.2) {\huge\sffamily $A$};
    \node[linecolor] at (270:1.2) {\huge\sffamily $B$};
    \node[linecolor] at (30:1.2) {\huge\sffamily $C$};

\end{tikzpicture}}}
     \hfill
     \subfloat[\label{fig:sphereABC}]{\resizebox{0.45\linewidth}{!}{\begin{tikzpicture}[
    line cap=round, line join=round,
    outline/.style = {very thick},
    seam/.style    = {very thick},                        
    hidden/.style  = {very thick, dashed, black!80},  
    secA/.style    = {fill=orange!0},
    secB/.style    = {fill=teal!0},
    secC/.style    = {fill=violet!0},
    every plot/.style = {samples=40, smooth},
    declare function={
      vis(\g)   = acos(sin(\tilt)*cos(\g-\azim));
      cx(\g,\x) = (sin(vis(\g)-\x)*\px + sin(\x)*\R*cos(\g))/sin(vis(\g));
      cy(\g,\x) = (sin(vis(\g)-\x)*\py + sin(\x)*\R*sin(\g))/sin(vis(\g));
    },
  ]
 
  \def\R{2.5}     
  \def\tilt{22}   
  \def\azim{10}  
  \def\cAB{210}
  \def\cBC{330}
  \def\cCA{90}
 
  \pgfmathsetmacro\px{\R*sin(\tilt)*cos(\azim)}
  \pgfmathsetmacro\py{\R*sin(\tilt)*sin(\azim)}
  \coordinate (P1) at (\px,\py);    
  \coordinate (P2) at (-\px,-\py);  
 
  \foreach \ga/\gb/\sty in {\cCA/\cAB/secA, \cAB/\cBC/secB, \cBC/\cCA/secC} {
    \pgfmathsetmacro\secwidth{mod(\gb-\ga+720,360)}
    \path[\sty]
      plot[domain=0:vis(\ga)] ({cx(\ga,\x)},{cy(\ga,\x)})
      arc[start angle=\ga, delta angle=\secwidth, radius=\R]
      -- plot[domain=vis(\gb):0] ({cx(\gb,\x)},{cy(\gb,\x)})
      -- cycle;
  }
 
  \node[circle, fill=gray!30, inner sep=8pt, label={[black]180:\large\textcolor{gray}{$Q'$}}] at (P2) {};
  
  \foreach \g in {\cAB,\cBC,\cCA}
    \draw[hidden] plot[domain=vis(\g):180] ({cx(\g,\x)},{cy(\g,\x)});
 
  \node[circle, fill=gray!50, inner sep=10pt, label={180:\large$Q$}] at (P1) {};
  
  \draw[outline] (0,0) circle (\R);
  \foreach \g in {\cAB,\cBC,\cCA}
    \draw[seam] plot[domain=0:vis(\g)] ({cx(\g,\x)},{cy(\g,\x)});
 
  \node[font=\Huge] at (140:1.6) {$A$};
  \node[font=\Huge] at (290:1.85) {$B$};
  \node[font=\Huge] at (25:2.05) {$C$};
\end{tikzpicture}}}
     \caption{(a) Zoomed-in view of the region $Q$, which surrounds the nontrivial support of \eqref{mtrip_def}. This triple point piece is universal, and insensitive to details of $P$ and the completion of $ABC$ outside of $Q$. (b) Zoomed out view of region $Q$ when $P$ is defined on a sphere and $A,B,C$ form a tripartition. In this case, there is a second localized contribution to $\wo$ coming from region $Q'$ on the opposite pole, which must cancel with $Q$ due to Gaussian $3$-positivity.}
\end{figure}

We therefore see that Gaussian $3$-positivity allows us to decompose $\rmo$ into separate pieces that each have nontrivial support only near the triple point, the boundary legs, or the interior regions as in Eq.~\eqref{QD-decomposition}. Furthermore, Eq.~\eqref{3-positivity_singleparticle} implies that all but the triple point contribution have positive determinant. The phase of $\det\rmo$ is thus determined entirely by this triple point piece, $\mtrip$. Let $\Pi_Q$ be the spatial projection onto a large region $Q$ surrounding the $A,B,C$ triple point as in Fig.~\ref{fig:triplepointABC}, and let $\mtrip^Q=\Pi_Q\mtrip\Pi_Q|_{\operatorname{Ran}(\Pi_Q)}$ be the restriction of $\mtrip$ to this region. We have 
\begin{equation}
    \det\rmo = \alpha \left[\det\mtrip^Q + O\left(e^{-|Q|/\xi}\right) \right],
    \label{M_truncation}
\end{equation}
where $|Q|$ denotes the linear size of $Q$, and $\alpha>0$ is some positive proportionality factor coming from the $M_{X|Y}$ and $M_X$ terms in \eqref{QD-decomposition}. 

We now claim that $\det\mtrip^Q$ is nonzero with a universal phase. To see this, note that $\mtrip^Q$ is entirely independent of the local structure of $A,B,C,$ and $P$ away from the triple point. 
Therefore, we can instead construct $\mtrip^Q$ in the case where $P$ is defined on a \emph{sphere} rather than an infinite plane, and where we tripartition the sphere into regions $A,B,C$ as in Fig.~\ref{fig:sphereABC}. In this case $P$ describes a pure tripartite state, so Gaussian $3$-positivity implies that $\det\rmo$ is strictly positive. Since there are now two triple points, at regions $Q$ and $Q'$, Eq.~\eqref{M_truncation} becomes
\begin{equation}
    \det\rmo = \alpha \det\mtrip^Q\det\mtrip^{Q'}>0.
\end{equation}
For this equation to be true, $\det\mtrip^Q$ must be nonzero and its phase must cancel that of $\det\mtrip^{Q'}$. However, any local change to $P$ in region $Q$ that maintains quasidiagonality (i.e. preserves the energy gap) cannot affect $\mtrip^{Q'}$ and vice versa. We conclude then that the phase of $\det\mtrip^Q$ must be independent from $\det\mtrip^{Q'}$ and therefore universal within a gapped phase.

\begin{figure}
    \centering
    \resizebox{0.25\textwidth}{!}{\begin{tikzpicture}[scale=1.10]
    \colorlet{linecolor}{black!52}
    \colorlet{dualcolor}{black!82} 
    \colorlet{paircolor}{black!11}
    \colorlet{triplecolor}{black!30}

    \def\R{2}
    \def\r{0.5} 
    \pgfmathsetmacro{\inr}{\R-\r}
    \pgfmathsetmacro{\outr}{\R+\r}
    \def\w{47} 

    \tikzset{
        boundary/.style={draw=dualcolor,line width=0.65pt},
        original/.style={draw=linecolor,line width=0.45pt,
                         dash pattern=on 2.2pt off 1.6pt},
        single/.style={font=\Large,inner sep=0pt},
        pair/.style={fill=paircolor,font=\normalsize,inner sep=1.7pt},
        triple/.style={fill=triplecolor,font=\large,inner sep=.5pt}
    }

    \filldraw[boundary,fill=paircolor,even odd rule]
        (0,0) circle (\outr) (0,0) circle (\inr);
    \pgfmathsetmacro{\halfband}{\r*sin(\w)}
    \foreach \angle in {90,210,330} {
        \begin{scope}[rotate=\angle]
            \fill[paircolor] (0,-\halfband) rectangle (\R,\halfband);
            \draw[boundary] (0,-\halfband) -- (\R,-\halfband);
            \draw[boundary] (0, \halfband) -- (\R, \halfband);
        \end{scope}
    }

    \filldraw[boundary,fill=triplecolor] (0,0) circle (0.65);
    \foreach \angle in {90,210,330} {
        \filldraw[boundary,fill=triplecolor] (\angle:\R) circle (0.65);
    }

    \draw[original] (0,0) circle (\R);
    \foreach \angle in {90,210,330} {
        \draw[original] (0,0) -- (\angle:\R);
    }

    \node[single] at (40:3) {$D$};
    \node[single] at (150:1.1) {$A$};
    \node[single] at (270:1.1) {$B$};
    \node[single] at (30:1.1) {$C$};
    \node[pair] at (210:1) {$AB$};
    \node[pair] at (330:1) {$BC$};
    \node[pair] at (90:1) {$AC$};
    \node[pair] at (150:\R) {$AD$};
    \node[pair] at (270:\R) {$BD$};
    \node[pair] at (30:\R) {$CD$};
    \node[triple] at (0,0) {$ABC$};
    \node[triple] at (210:\R) {$ABD$};
    \node[triple] at (330:\R) {$BCD$};
    \node[triple] at (90:\R) {$ACD$};

    \draw[<->,>=latex,line width=0.5pt] (-\outr,0) -- (-\inr,0);
    \node[pair] at (-\R,0.22) {$2l$};
\end{tikzpicture}}
    \caption{Nonzero supports of functions of the form given in Eq.~\eqref{smooth-def}. The dashed lines indicate the original boundaries between regions \(A,B,C,D\). The labels indicate which of the $h_X$ have nonzero support within the corresponding region.}
    \label{fig:smooth_ABC}
\end{figure}
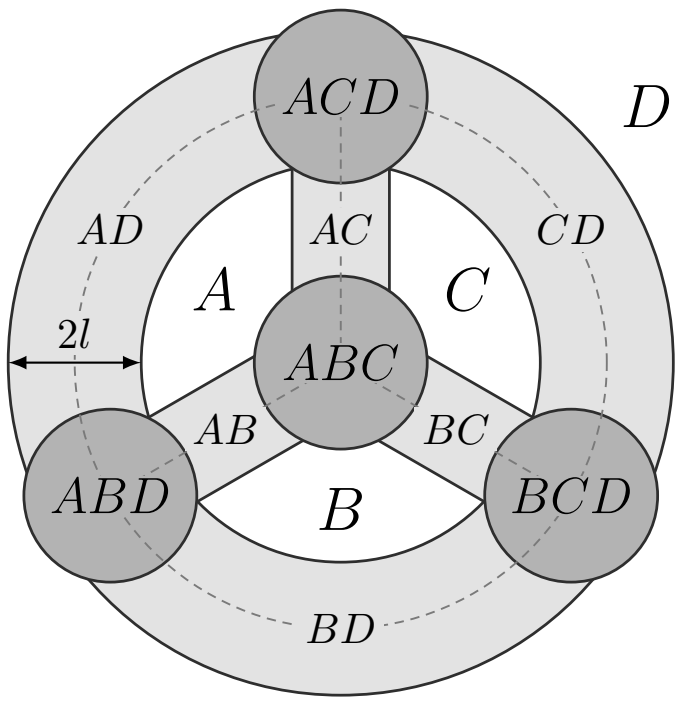

We also note that it is not necessary to require that $\Pi_A,\Pi_B,\Pi_C,\Pi_D$ are orthogonal projectors. From Eq.~\eqref{naimark}, we see that the same Gaussian $3$-positivity and locality arguments apply to any matrix of the form
\begin{equation}
    \mo\phantom{}_{,\Phi}=\Phi_A\otimes \pa+\Phi_B\otimes \pb+\Phi_C\otimes \pc+\Phi_D\otimes \id_n,
\end{equation}
where the $\Phi_X$ are positive, diagonal matrices with nonzero supports that overlap at most three at a time within any given region.
In particular, this means that $\wo$ is invariant under any deformation of the $ABC$ boundaries, and we are even allowed to ``blur" the boundaries together. Explicitly, let $L$ denote the linear size of the $A,B,C$ regions and let $\Phi_X=\sum_{\r\in\Lambda} h_X(\r)|\r\>\<\r|$, where the $h_X$ are smooth functions satisfying $h_A+h_B+h_C+h_D=1$ and
\begin{equation}
    h_X(\r)=
    \begin{cases}
        1 & \r\in X \text{ and } \operatorname{dist}(\r,\partial X)>l\\
        0 & \r\notin X \text{ and } \operatorname{dist}(\r,\partial X)>l
    \end{cases}
    \label{smooth-def}
\end{equation}
for some $0<l<L$, as in Fig.~\ref{fig:smooth_ABC}. 
Then we can again isolate the phase of $\det\rmphi$ to a region $Q$ around the $ABC$ triple point, and we find
\begin{equation}
    \frac{\det\rmphi}{|\det\rmphi|}=\frac{\det\rmo}{|\det\rmo|} 
    \label{smoothing_equivalence}
\end{equation}
up to errors exponentially small in $|Q|$.

\subsection{Deriving equation \eqref{WZ_sharp}}
In the previous section, we showed that Gaussian $3$-positivity implies two types of universality for $\wo$: (i) $\wo$ takes the same value for all states within a gapped, number conserving, non-interacting fermion phase; and (ii) $\wo$ takes the same value if we replace the sharp boundaries separating $A, B, C, D$ with ``blurry'' boundaries with a length scale $l$, as in Eq.~(\ref{smoothing_equivalence}). We now show that the second type of universality provides a way to compute $\wo$ and derive the formula (\ref{WZ_sharp}).

The key idea is to 
take the smoothing length $l$ in (\ref{smooth-def}) to be much larger than the correlation length $\xi$ and let
\begin{equation}    
f(\r)=h_A(\r)\pa+h_B(\r)\pb+h_C(\r)\pc+h_D(\r)\id.
\label{fdef}
\end{equation}
Since $f(\r)$ is a convex combination of at most three elements in $\{\pa,\pb,\pc,\id\}$ for every $\r\in\Lambda$, we know that $f(\r) \in \gln$ by the invertibility condition \eqref{invertibility_condition}. Thus, $f$ defines a smooth map from $\mathbbm{R}^2\rightarrow \gln$.


In the next section, we study $\det\rmphi/|\det\rmphi|$ for such smooth functions $f :\mathbbm{R}^2\rightarrow \gln$. We find that in the limit that $f$ varies slowly with respect to $\xi$, the phase of $\det\rmphi$ is proportional to the Chern number of $P$ multiplied by a Wess-Zumino integral. For the case at hand, this calculation gives
\begin{equation}
    \frac{\det\rmphi}{|\det\rmphi|}=\exp\bigg(\frac{\nu(P)}{12\pi i}\underset{\mathbbm{R}^2\times [0,1]\hfill}{\int\Tr(F^{-1}dF)^{\wedge 3}}\bigg),
    \label{WZ_computation}
\end{equation}
where equality holds up to multiplicative errors of order $(\xi^3/l)^{1/4}$
in the exponent, and where $\nu(P)$ is the real space Chern number, and $F: \mathbbm{R}^2 \times [0,1] \rightarrow \gln$ is a smooth function such that $F(\r,0)=\id$ and $F(\r,1)=f(\r)$.

Combining equations \eqref{smoothing_equivalence}, \eqref{WZ_computation} and (\ref{sing_part_omega}), we therefore find that $\wo$ is given by 
\begin{equation}
    \wo =\exp\bigg(\frac{\nu(P)}{12\pi i}\underset{\mathbbm{R}^2\times [0,1]\hfill}{\int\Tr(F^{-1}dF)^{\wedge 3}}\bigg).
\end{equation}
In this integral, $F$ is a map from $\mathbbm{R}^2 \times [0,1] \rightarrow \gln$. Since $F$ approaches a constant as $\r \rightarrow \infty$ and $F$ takes a constant value on $\mathbbm{R}^2 \times \{0\}$, we can use $F$ to define a map from the 
tetrahedron $\Delta \rightarrow \gln$. Denoting the latter map by $\tilde{g}$, and using the fact that the Wess-Zumino integral is invariant under reparameterization, we obtain
\begin{equation}
    \wo =\exp\bigg(\frac{\nu(P)}{12\pi i}{\int_\Delta \Tr(\tilde{g}^{-1}d\tilde{g})^{\wedge 3}}\bigg).
\label{omegafinal}
\end{equation}
Furthermore, given the structure of the function $f$---namely the fact that $f(\r)$ takes on the constant values $\pa, \pb, \pc, \id$ for $\r$ in the interior of $A, B, C, D$ and is a convex combination of at most three elements of $\{\pa, \pb, \pc, \id\}$ for all $\r$---we can use reparameterization invariance to ensure that $\tilde{g}$ maps the four vertices of the tetrahedron $\Delta$ to $\{\pa, \pb, \pc, \id\}$, and linearly interpolates between these permutations on each of the faces of $\partial \Delta$. In this way, we can ensure that the integral in (\ref{omegafinal}) is identical to the Wess-Zumino integral that appears in (\ref{WZ_sharp}). Identifying $\nu(P)$ with $c_-$, we obtain the desired formula (\ref{WZ_sharp}).

\subsection{Smooth version of the formula (\ref{WZ_sharp})}
We now prove the smooth result used in Eq.~\eqref{WZ_computation}. Let $f:\mathbbm{R}^2\rightarrow \gln$ be a smooth function that varies slowly with respect to the correlation length $\xi$. Specifically, we require that there exists an $l$ such that 
\begin{equation}
    \norm{\nabla f}\leq l^{-1} \qquad\qquad l\lambda\gg\xi^3,
    \label{derivative_bound}
\end{equation}
where $\lambda$ is the smallest singular value of $f$, i.e. 
\begin{equation}
    \norm{f(\r)v}\geq \lambda \norm{v}, \quad \forall \r\in\Lambda.
\end{equation}
Additionally, we require that $f$ approaches the identity sufficiently fast as $\r\rightarrow\infty$:
\begin{equation}
    \norm{f(\r)-\id}\leq \frac{c}{(1+|\r|)^\delta}
    \label{decay}
\end{equation}
for some $c>0$ and $\delta>2$.

Our main object of interest is the phase of the determinant
\begin{equation}
\det\rp{\Bigl(\sum_{\r\in\Lambda} |\r\>\<\r|\otimes f(\r)\Bigr)} \equiv \det\rmf 
\end{equation}
(Note that the decay rate $\delta$ in Eq.~\eqref{decay} ensures that $f-\id$ is trace class, so this determinant is well-defined). The physical meaning of $\det\rmf$ is that it corresponds to a ``smoothed'' replica expectation value of the form
\begin{equation}
\det\rmf = \rpsileft \hat{O}_f\rpsiright    
\end{equation}
where $\hat{O}_f$ is the Gaussian operator that acts on the replica lattice system via 
\begin{equation}
    \hat{O}_f|0\>=|0\>,\qquad \hat{O}_f(c^r_j)^\dagger\hat{O}_f^{-1}=\sum_{r'} f(j)_{r'r}(c^{r'}_j)^\dagger.
\end{equation} 

To compute the phase of $\det \rmf$, note that since $\pi_2(\gln)$ is trivial, there exists a path $F(\cdot,t)$ of functions in $\gln$ with $F(\r,0)=\id$ and $F(\r,1)=f(\r)$, which can be chosen to have the same derivative and decay bounds as in \eqref{derivative_bound} and \eqref{decay} for every $t$. This allows us to compute the phase of $\det \rmf$ as
\begin{align}
    \frac{\det\rmf}{|\det\rmf|}
    &=\exp \int_0^1\frac{d}{dt}i\operatorname{Im}\Tr\log \rmft dt\nonumber\\
    &=\exp \int_0^1 i\operatorname{Im}\Tr\Bigl(\left(\rmft\right)^{-1}\frac{d}{dt}\rmft\Bigr) dt,
    \label{path_integral}
\end{align}
where $\mft=\sum_{\r\in\Lambda} |\r\>\<\r|\otimes F(\r,t)$. We show in Appendix \ref{app:invertibility} that $\rmft$ is boundedly invertible for any $F$ satisfying \eqref{derivative_bound}, so this expression is well-defined. 

\begin{figure}
    \centering
    \resizebox{0.3\textwidth}{!}{\begin{tikzpicture}
    \def\sca{1.1}
    \foreach \x in {-1,0,1,2} {
        \draw[gray!60] (\x,-1) -- (\x,2);
    }
    \foreach \y in {0,1} {
        \draw[gray!60] (-2,\y) -- (3,\y);
    }

    \draw[very thick]
        (0,0) rectangle (1,1);

    \fill (0,0) circle (2pt);
    \node[below left,scale=\sca] at (0,0) {$\ro$};

    \draw[<->]
        (0,-0.25) -- (1,-0.25)
        node[midway,below,scale=\sca] {$s$};

    \draw[<->]
        (1.25,0) -- (1.25,1)
        node[midway,right,scale=\sca] {$s$};

    \node[scale=\sca] at (0.5,0.5){$\Pi_{\ro}$};

\end{tikzpicture}}
    \caption{Division of the lattice into square patches of side length $s$.}
    \label{fig:patch}
\end{figure}
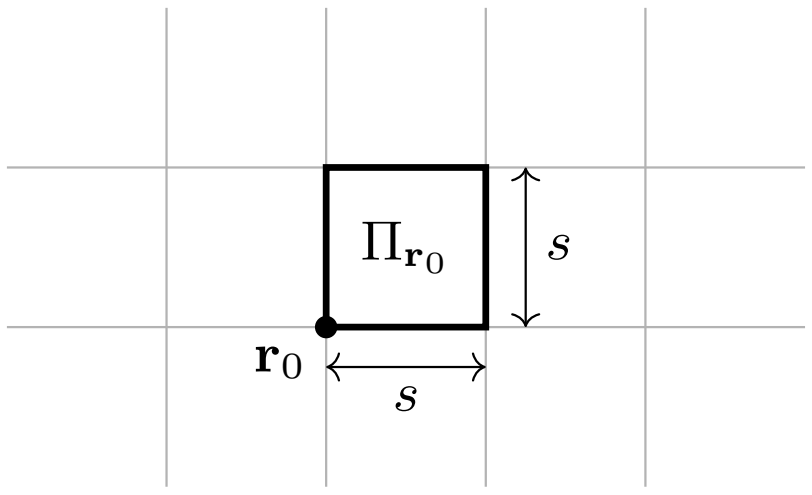

Our goal now is to compute the imaginary part of $\Tr M_t=\Tr(\rmft)^{-1}\frac{d}{dt}\rmft$ to leading order in $\xi^3/(l\lambda)$. We do this by locally expanding in spatial derivatives of $F$. Explicitly, for points near $\r=\ro$ we have 
\begin{equation}
    \mft=(\id_\Lambda\otimes F + X\otimes \partial_x F + Y\otimes \partial_y F) + O\Big(\frac{|\r-\ro|}{l}\Big),
\end{equation}
where $X$ and $Y$ are the lattice position operators centered at $\ro$, and the $F$'s are evaluated at $(\ro,t)$. We now use this expansion to determine the contribution to $i\operatorname{Im}\Tr M_t$ for points near $\ro$. Let $\Pi_{\ro}$ denote a square patch of side length $s$ anchored at $\ro$, as in Fig.~\ref{fig:patch}, and let $\tr$ denote the trace over sites in $\Pi_{\ro}$. In Appendix \ref{app:2_order} we show that the leading contribution to the trace near $\ro$ is second order in spatial derivatives of $F$, and is given by
\begin{multline}
    i\operatorname{Im}\tr M_t
    =\frac{1}{2}\tr[PXP,PYP] \big(\Tr([A_x,A_y]A_t)+D\big)\\
    + O\Big(s^2\frac{\norm{\partial_t F}}{\lambda}\Big(\frac{s}{l\lambda}\Big)^3\Big),
    \label{patch_approx}
\end{multline}
where $A_q=F^{-1}\partial_q F$, and where
\begin{equation}
    D=\partial_x\operatorname{Tr}(A_yA_t)-\partial_y\operatorname{Tr}(A_xA_t).
\end{equation}
As explained in Appendix B of \cite{Fan_2023} (see also Appendix C of \cite{Kitaev_2006}), the trace over $\Pi_{\r_0}$ on the right hand side of \eqref{patch_approx} is approximately equal to the real-space Chern number times the area of the patch, with errors scaling as $\xi/s$:
\begin{equation}
    \tr[PXP,PYP]=\frac{\nu(P)}{2\pi i}\int_{\Pi_{\ro}}dx\wedge dy + O(\xi/s).
\end{equation}
Note also that $\Tr([A_x,A_y]A_t)$ and $D$ are 
of order $O(\frac{\norm{\partial_t F}}{\lambda}(\frac{s}{l\lambda})^2)$. Minimizing the errors by setting $s=(\xi l\lambda)^{1/4}$, we see that the next leading terms are suppressed by a factor of $(\xi^3/(l\lambda))^{1/4}$ and we can neglect them. We therefore find that
\begin{align}
    i\operatorname{Im}\tr M_t dt
    &=\frac{\nu(P)}{4\pi i}\int_{\Pi_{\ro}} \Tr([A_x,A_y]A_t)(dx\wedge dy) dt\nonumber\\
    &\qquad\quad+\frac{\nu(P)}{4\pi i}\int_{\Pi_{\ro}} D(dx\wedge dy) dt\nonumber\\
    &=\frac{\nu(P)}{12\pi i}\int_{\Pi_{\ro}} \Tr(A\wedge A\wedge A)\nonumber\\
    &\qquad\quad+\frac{\nu(P)}{4\pi i}\int_{\Pi_{\ro}} d[\Tr(A A_t)\wedge dt].
    \label{patch_result}
\end{align}

To compute the full trace appearing in Eq.~\eqref{path_integral}, we divide the entire lattice into square patches $\Pi_{\r_0}$ of size $s$, compute the trace on each patch separately, then sum over all the patches. This has the effect of taking the integrals in \eqref{patch_result} over all of $\mathbbm{R}^2$ rather than over a single patch. Since the second term is a total derivative, and $A\rightarrow0$ as $\r\rightarrow\infty$, this term vanishes and we find 
\begin{equation}
    i\operatorname{Im}\Tr M_t dt=\frac{\nu(P)}{12\pi i}\int_{\mathbbm{R}^2} \Tr(A\wedge A\wedge A).
\end{equation}
Inserting this into Eq.~\eqref{path_integral}, we conclude that 
\begin{equation}
    \frac{\det \rmf}{|\det \rmf|}
    =\exp\bigg(\frac{\nu(P)}{12\pi i}\int_0^1 \sum_{\r_0}\int_{\Pi_{\ro}}\Tr A^{\wedge 3}\bigg)
\end{equation}
up to multiplicative errors in the exponent that are polynomial in $(\xi^3/(l\lambda))^{1/4}$.

\section{Examples}
\label{sec:examples}
In this section, we apply our formula (\ref{WZ_sharp}) to several examples of replica probes. Our results are summarized in Table~\ref{tab:replica-probes}.

\begin{table*}
\caption{\label{tab:replica-probes}%
Summary of the replica probes considered in this section.
A dash indicates that we do not
establish whether the probe satisfies interacting
$3$-positivity. The last column indicates whether the
underlying unsigned permutations define a $3$-manifold.}
\begin{ruledtabular}
\begin{tabular}{lcccc}
 & & \multicolumn{2}{c}{$3$-positivity} & \\
\cline{3-4}
Example & $\wo$
        & Gaussian & Interacting & $3$-manifold \\
\hline
R\'enyi modular commutator (\ref{renyi-mod-comm-ex})
    & $e^{-2\pi i c_- q(m,n)/24}$
    & Yes & Yes & Yes \\
Lens-space multi-entropy (\ref{lens-ex})
    & $e^{2\pi i c_- (r-1/r)/12}$
    & Yes & - & Yes \\
Five-replica example (\ref{5-replica-ex})
    & $e^{2\pi i c_-/2880}$
    & Yes & - & No \\
Three-replica example (\ref{3-replica-ex})
    & $e^{-2\pi i c_-/48}$
    & Yes & No & No \\
\end{tabular}
\end{ruledtabular}
\end{table*}

\subsection{R\'enyi modular commutator}
An interesting family of examples is given by the ``R\'enyi modular commutator" $\omega_{m,n}$~\cite{sheffer2026,Gass_2026}---an entanglement probe parameterized by two positive integers $m, n$.\footnote{More generally, $\omega_{m,n}$ can be defined for \emph{real} $m, n > 0$, but here we take $m, n$ to be integers in order to connect with the replica formalism.} This quantity is defined as the phase
\begin{equation}
    \omega_{m,n}=\frac{\<\Psi|\rho_{AB}^m\rho_{BC}^n|\Psi\>}{|\<\Psi|\rho_{AB}^m\rho_{BC}^n|\Psi\>|},
\end{equation}
where $\rho_{AB}$ and $\rho_{BC}$ are the reduced density matrices of the state $\Psi$ restricted to regions $A\cup B$ and $B\cup C$. 

Importantly, $\omega_{m,n}$ can also be written as a replica probe of the form (\ref{replica_def}). To do this, consider a system with $m+n+1$ replicas. Let $\sigma_a, \sigma_b, \sigma_c$ denote unsigned permutations
\begin{align}
  \sigma_a &= \bpm 1 & n+2 & n+3 & \cdots & m+n+1\epm  \nonumber \\
  \sigma_b &= \bpm 1 & 2 & \cdots & m + n + 1 \epm  \nonumber \\
  \sigma_c &= \bpm 1 & 2 & \cdots & n + 1 \epm.
\label{sigmamodcomm}
\end{align}
Notice that $\sigma_a, \sigma_b, \sigma_c$ are all cyclic permutations. Given any ordered cycle $\sigma=(i_1, i_2, \dots, i_k)$, define $\mathcal{S}_\sigma$ to be the \emph{signed} permutation matrix with
\begin{align}
    \mathcal{S}_\sigma \hat{e}_{i_n} &= -\hat{e}_{i_{n+1}}, \quad n = 1,...,k-1, \nonumber\\
\mathcal{S}_\sigma \hat{e}_{i_k} &= \hat{e}_{i_{1}}
\label{signed_perm}
\end{align}
and with $\mathcal{S}_\sigma \hat{e}_j = \hat{e}_j$ for all other basis vectors. With this definition, and using the ordered cycles $\sigma_a, \sigma_b, \sigma_c$ in (\ref{sigmamodcomm}), one can check that~\cite{Gass_2026}
\begin{align}
\Sigma(\mathcal{S}_{\sigma_a}, \mathcal{S}_{\sigma_b}, \mathcal{S}_{\sigma_c};\Psi) = \<\Psi| \rho_{AB}^m \rho_{BC}^n |\Psi\> 
\label{modcommrepid}
\end{align}
so $\omega_{m,n}$ is equivalent to the replica probe
\begin{align}
\omega_{m,n} = \omega(\mathcal{S}_{\sigma_a}, \mathcal{S}_{\sigma_b}, \mathcal{S}_{\sigma_c};\Psi).
\label{renyi-mod-comm-ex}
\end{align}

In addition to being a replica probe, $\omega_{m,n}$ also has the interacting $3$-positivity property (\ref{int-3-positivity}); this follows straightforwardly from the identity (\ref{modcommrepid}) together with general properties of $\<\Psi| \rho_{AB}^m \rho_{BC}^n |\Psi\>$, as discussed in Ref.~\cite{Gass_2026}. 

This interacting $3$-positivity property means that $\omega_{m,n}$ is viable as an \emph{interacting} invariant. It also implies that $\omega_{m,n}$ is well-defined and universal for \emph{non-interacting} fermion states and that we can compute it using our formula (\ref{WZ_sharp}).

Conveniently, the value of $\omega_{m,n}$ was already computed for gapped non-interacting fermion models in Ref.~\cite{Gass_2026}, using a different technique. The result was found to be
\begin{equation}
\label{wmn_conjecture}
\begin{gathered}
    \omega_{m,n}=\exp\left\{-\frac{2\pi i}{24}q(m,n) c_-\right\},\\
    q(m,n)=\frac{m}{m+1}+\frac{n}{n+1}-\frac{m+n}{m+n+1}.
\end{gathered}
\end{equation} 

We have numerically evaluated our formula (\ref{WZ_sharp}) with the above signed permutation matrices $\mathcal{S}_{\sigma_a}, \mathcal{S}_{\sigma_b}, \mathcal{S}_{\sigma_c}$ and we find good agreement with (\ref{wmn_conjecture}) for all $m, n \leq 3$.


\subsection{Lens-space multi-entropy}
\label{sec:lens}
Another family of examples is given by the phase of the ``lens-space multi-entropy'' $\Phi_r$. This quantity was originally defined as a replica probe for \emph{bosonic} states in Refs.~\cite{sheffer2025,sheffer2026}. Specifically, $\Phi_r$ was defined as an expectation value of the form
$\<\Psi^{\otimes 2r}| \hat{\pi}_{a, A} \hat{\pi}_{b, B} \hat{\pi}_{c, C}|\Psi^{\otimes 2r}\>$ where $\hat{\pi}_{a}, \hat{\pi}_{b}, \hat{\pi}_{c}$ are bosonic replica permutation operators acting on $2r$ replicas which implement the following permutations:
\begin{align}
    \pi_a &= \bpm r & r-1 & \cdots &1 \epm \bpm r+1 & r+2 & \cdots & 2r \epm \nonumber \\
    \pi_b &= \bpm 1 & r+1\epm \bpm 2 & r+2 \epm \bpm 3 & r+3 \epm \cdots \bpm r & 2r \epm \nonumber \\
    \pi_c &= \bpm 1 & r+2\epm \bpm 2 & r+3 \epm \bpm 3 & r+4 \epm \cdots \bpm r & r+1 \epm    
\end{align}

To apply our formula (\ref{WZ_sharp}), we need to generalize $\Phi_r$ to fermionic states. This amounts to lifting $\pi_a, \pi_b, \pi_c$ to \emph{signed} permutation matrices. We consider the following sign choice:
\begin{equation}
    \pa^f=\bpm \mathcal{S}_\sigma^{-1} & 0 \\ 0 & \mathcal{S}_\sigma \epm, \ 
    \pb^f=\bpm 0 & \id \\ -\id & 0 \epm, \
    \pc^f=\bpm 0 & \mathcal{S}_\sigma^{-1} \\ -\mathcal{S}_\sigma & 0 \epm,
\label{lens-ex}
\end{equation}
where $\mathcal{S}_\sigma$ is defined according to Eq.~\eqref{signed_perm} with $\sigma=(1, \dots, r)$. We then define our fermionic generalization $\Phi_r^{f}$ by
\begin{align}
    \Phi_r^f = \Sigma(\pa^f, \pb^f, \pc^f;\Psi)
\end{align}

Importantly, one can check that $\pa^f, \pb^f, \pc^f$ satisfy conditions (\ref{reality_condition}) and (\ref{invertibility_condition}), and hence have the Gaussian $3$-positivity property (\ref{gaussian-positivity}). It follows that the corresponding replica probe $\wo$ is well-defined and universal for non-interacting fermion states and we can use our formula (\ref{WZ_sharp}) to compute it. Indeed, we have numerically evaluated the integral in (\ref{WZ_sharp}) for $r \leq 6$, and we find a good fit to the formula
\begin{align}
\frac{\Phi_r^f}{|\Phi_r^f|}&=\wo= \exp\left(\frac{2\pi i c_-}{12}\left(r-\frac{1}{r}\right)\right).
\label{ferm-lens-form}
\end{align}
It is interesting to compare the above expression with the formula for the \emph{bosonic} lens-space multi-entropy proposed by Ref.~\cite{sheffer2026}. In particular, if we specialize to the case of invertible states (e.g.~states without anyon excitations), the formula from \cite{sheffer2026} reduces to
\begin{align}
\frac{\Phi_r}{|\Phi_r|}&= \exp\left(\frac{2\pi i c_-}{24}\left(-r-\frac{2}{r}\right)\right).
\label{bose-lens-form}
\end{align}
To compare (\ref{ferm-lens-form}) and (\ref{bose-lens-form}), consider the (invertible) $E_8$ state with $c_- = 8$. This state is believed to be adiabatically connected to a non-interacting fermion ground state with Chern number $8$. Therefore if $\wo$ is constant along this adiabatic path, then the two formulas should agree for $c_- = 8$. Indeed, the two formulas do agree for $c_- = 8$, consistent with the possibility that $\wo$ is a good invariant for interacting fermion ground states. 

\subsection{Non-manifold example with five replicas}
Another interesting example is given by a replica probe with $n = 5$ replicas and the following triplet of signed permutation matrices:
\begin{equation}
    \pa=\mathcal{S}_{(45)},\ \ \  \pb=\mathcal{S}_{(234)}, \ \ \ 
    \pc=\bpm 0&0&0&0&1\\ 0&0&1&0&0\\ -1&0&0&0&0\\ 0&0&0&1&0\\ 0&1&0&0&0 \epm,
\label{5-replica-ex}
\end{equation}
Again, one can check that
$\pa, \pb, \pc$ satisfy conditions (\ref{reality_condition}) and (\ref{invertibility_condition}), and hence have the Gaussian $3$-positivity property (\ref{gaussian-positivity}). One can also check that $\pa, \pb, \pc$ satisfy the interacting $3$-reality condition (\ref{interacting_rc}).

These results imply that the corresponding replica probe $\wo$ is universal on non-interacting fermion states, and is a candidate for an invariant on interacting states. Numerically evaluating our formula \eqref{WZ_sharp}, we find good agreement with 
\begin{equation}
\wo=e^{\frac{2\pi i c_-}{2880}} 
\end{equation}

One reason that this example is interesting is that if we interpret $\wo$ as a partition function on a $3D$ simplicial complex, following the construction in Ref.~\cite{sheffer2025}, then the resulting complex is \emph{not} a $3$-manifold.\footnote{The non-manifold nature of this simplicial complex is due to a singular point at the ABC vertex: one can check that the ``link''---i.e.~$2D$ surface---that encloses the ABC vertex is not a sphere, as it should be for a $3$-manifold, but rather a torus.} Hence this (candidate) invariant does not have a standard field theory interpretation. 

\subsection{Example with Gaussian $3$-positivity but not interacting $3$-positivity}
As a final example, consider the following triplet of signed permutation matrices: 
\begin{equation}
    \pa=\bpm 1&0&0\\ 0&0&1\\ 0&-1&0 \epm, \
    \pb=\bpm 0&1&0\\ -1&0&0\\ 0&0&1 \epm, \
    \pc=\bpm 0&0&1\\ 0&1&0\\ -1&0&0 \epm
    \label{3-replica-ex}
\end{equation}
One can check that these matrices satisfy conditions (\ref{reality_condition}) and (\ref{invertibility_condition}), and therefore have the Gaussian $3$-positivity property. It follows that the replica probe $\wo$ is well-defined and universal for non-interacting fermion systems. Numerically evaluating (\ref{WZ_sharp}), we find
\begin{align}
    \wo = e^{-\frac{2\pi i c_-}{48}}
\end{align}

At the same time, $\wo$ is \emph{not} universal on interacting fermion states, as it fails the interacting $3$-positivity condition at the $ABC$ trijunction. To see this, consider  $\Sigma(\vp, \Psi_{ABC})$ where $\Psi_{ABC}$ is a \emph{bosonic} pure tripartite state. In this case, one can check that $\Sigma(\vp, \Psi_{ABC}) = \Tr((\rho_{AB}^{T_B})^3)$ where $\rho_{AB}$ is the reduced density matrix of $\Psi_{ABC}$ on region $AB$, and $T_B$ denotes the partial transpose. The quantity $\Tr((\rho_{AB}^{T_B})^3)$ is known to be negative for certain states (see Appendix B of \cite{Elben_2020}) so $\Sigma(\vp, \Psi_{ABC})$ does not have the required positivity property (\ref{int-3-positivity}).

\section{Discussion}
\label{sec:discussion}
In this paper, we have established two results about replica probes in non-interacting fermion systems. First, we have shown that a replica probe $\woperms{\pa}{\pb}{\pc}$ is universal for gapped non-interacting fermion ground states if and only if the associated signed permutation matrices $\pa, \pb, \pc$ have the Gaussian $3$-positivity property (\ref{gaussian-positivity}). Second, we have shown that  for any $\pa, \pb, \pc$ with the Gaussian $3$-positivity property, the value of  $\woperms{\pa}{\pb}{\pc}$ is given by the formula (\ref{WZ_sharp}).


While our derivation assumes a non-interacting fermion ground state, it is plausible that our results can also be used to compute replica probes for \emph{interacting} invertible states. The key point is that every fermionic invertible phase is believed to contain a representative non-interacting fermion state. Therefore if a replica probe $\wo$ is a ``good invariant'' for invertible phases---in the sense that it takes a universal value for generic states throughout the phase---then this universal value must be given by our formula
(\ref{WZ_sharp}). 

Given the above line of reasoning, a key question is to understand which replica probes $\wo$ are good invariants for interacting invertible phases. The most optimistic scenario is that \emph{all} replica probes obeying the interacting $3$-positivity condition (\ref{int-3-positivity}) are good invariants. If that is the case, then (\ref{int-3-positivity}) is a necessary and sufficient condition for universality within invertible phases, and furthermore, the formula (\ref{WZ_sharp}) applies throughout these phases. It would be interesting to investigate whether this optimistic scenario holds. 

The analysis in this paper can be generalized in several directions. One direction is to introduce \emph{symmetry} into the story. In particular we could consider symmetry-twisted replica probes and study them in the context of non-interacting fermion systems. Ref.~\cite{sohal2026}, showed that such symmetry-twisted probes can be used to diagnose 2D bosonic SPT phases, so it seems likely that their fermionic analogs can provide probes of \emph{fermionic} SPT phases.


Another direction is to consider systems in other spatial dimensions. Let $\{A_i\}_{i=0}^d$ be $d+1$ regions that partition the $d$-ball such that they all meet at a single central point, generalizing $A,B,C$ in Fig.~\ref{fig:ABC_geometry}. Then the arguments in \ref{sec:universality} show that as long as the signed permutation matrices $\{\pi_{a_0},\dots,\pi_{a_d}\}$ obey a Gaussian $(d+1)$-positivity property analogous to (\ref{gaussian-positivity}), then the expectation value $\rpsileft \prod_{i=0}^d \hat{\pi}_{a_i, A_i}\rpsiright$ 
has a universal complex phase for non-interacting fermion states. This complex phase may also be universal for \emph{interacting} invertible states if $\{\pi_{a_0},\dots,\pi_{a_d}\}$ satisfy an interacting $(d+1)$-positivity property analogous to (\ref{int-3-positivity}). An interesting example occurs already in dimension $d=1$, where replica probes of this kind may provide many-body invariants for distinguishing between the trivial and topological phases of the one-dimensional Kitaev chain~\cite{Kitaev_2001}. 

\acknowledgments

J.G. and M.L. acknowledge the support of the Leinweber Institute for Theoretical Physics at the University of Chicago. This work was supported in part by a Simons Investigator grant (M.L.).

\begin{appendix}

\section{Proofs for reality and invertibility conditions}
\label{app:positivity_proofs}
\newcommand{\tx}{\Tilde{X}}
\newcommand{\ty}{\Tilde{Y}}
\newcommand{\tz}{\Tilde{Z}}
\newcommand{\nmat}{N_{XYZ}}
\newcommand{\hx}{h_x}
\newcommand{\hy}{h_y}
\newcommand{\hz}{h_z}
\newtheorem{theorem}{Theorem}
In this appendix we prove the reality and invertibility conditions given in equations \eqref{reality_condition} and \eqref{invertibility_condition}. For the following, let $\nmat=\tx\otimes \px+\ty\otimes \py+\tz\otimes \pz$, where $\px,\py,\pz$ are $n\times n$ signed permutation matrices.

\begin{theorem}
    The following are equivalent
    \begin{enumerate}
        \item[(1)] $\det \nmat$ is real for any choice of finite-dimensional, Hermitian $\tx,\ty,\tz$ 
        \item[(2)] There exists orthogonal $U,V$ such that 
    \begin{equation}
        U \pi_q V^T = \pi_q^T,\qquad q=x,y,z
        \label{rc}
    \end{equation}
    \end{enumerate}
\end{theorem}
\begin{proof}
    \phantom{}\\$(2)\implies (1)$: Note that 
    \begin{equation}
        \frac{\det U}{\det V}\det\px=\det(U\px V^{-1})=\det(\px^T)=\det\px,
    \end{equation}
    so $\det U/\det V=1$. Then since the $\pi_q$ are real, for any Hermitian matrices $\tx,\ty,\tz$ of dimension $m$ we have
    \begin{align}
        (\det\nmat)^*
        &=\det(\tx\otimes \px^T +\ty\otimes \py^T +\tz\otimes \pz^T)\nonumber\\
        &=\left(\frac{\det U}{\det V}\right)^m\det\nmat\nonumber\\
        &=\det\nmat.
    \end{align}

    \noindent$(1)\implies (2)$: Without loss of generality, we can take $\pi_z=\id_n$ so that we have $V=U$ in \eqref{rc}. One can then always translate back to the more general case by setting $U=\pi_z^TO$ and $V=O\pi_z$ , for some $O$ that reverses the triple $(\pi_x\pi_z^T,\pi_y\pi_z^T,\id_n)$. 

    Now take $\tilde Z=\id_n$ and define 
    \begin{equation}
        \tilde X(z)=\frac{1}{2}\big(z\px + \Bar{z}\px^T\big),\quad 
        \tilde Y(z)=\frac{1}{2}\big(z\py + \Bar{z}\py^T\big),
    \end{equation}
    which are Hermitian for every $z\in\mathbbm{C}$. From (1), we then have
    \begin{multline}
        \det(\id+\tx(z)\otimes \px+\ty(z)\otimes \py)\\
        =\det(\id+\tx(z)\otimes \px^T+\ty(z)\otimes \py^T).
        \label{z_equality}
    \end{multline}
    Both sides are polynomial in $z$ and $\Bar{z}$, so equality must hold for every power of $z$ and $\Bar{z}$ separately. In particular, equality holds for terms that only contain powers of $z$, which is obtained by setting $\Bar{z}=0$. 
    
    We now construct an orthogonal $U$ that reverses $\px$ and $\py$. Taking $z=-1$ and $\Bar{z}=0$ in \eqref{z_equality}, we have
    \begin{multline}
        \det\left(\id-\frac{1}{2}(\px\otimes\px+\py\otimes\py)\right)\\
        =\det\left(\id-\frac{1}{2}(\px\otimes\px^T+\py\otimes\py^T)\right).
        \label{z_specific}
    \end{multline}
    Let $\Omega=\sum_i e_i\otimes e_i$ where $\{e_i\}$ form an $n$-dimensional orthonormal basis. Then $(\px\otimes\px)\Omega=(\py\otimes\py)\Omega=\Omega$, which follows from the fact that $\px,\py$ are orthogonal and the property $(K\otimes \id_n)\Omega=(\id_n\otimes K^T)\Omega$. The operator on the left hand side of \eqref{z_specific} annihilates this vector and is thus singular, meaning the right hand side is singular as well. 

    There therefore exists a real vector $v=\sum_i e_i\otimes f_i$ such that 
    \begin{equation}
        \frac{1}{2}(\px\otimes\px^T+\py\otimes\py^T)v=v. 
    \end{equation}
    Since $\px\otimes\px^T$ and $\py\otimes\py^T$ are both orthogonal, this equality can only be satisfied if we simultaneously have $(\px\otimes\px^T)v$ and $(\py\otimes\py^T)v$ equal to $v$. We can then define $U$ as the real orthogonal matrix such that $f_i=Ue_i$, so that $v=(\id\otimes U)\Omega$. From $(\pi_q\otimes\pi_q^T)v=v$ for $q=x,y$, we therefore have 
    \begin{equation}
        \begin{gathered}
            \Omega=[\pi_q\otimes(U^T\pi_q^T U)]\Omega=[\id\otimes (\pi_q^T U^T\pi_q^T U)]\Omega\\
            \implies U\pi_q U^T=\pi_q^T.
        \end{gathered}
    \end{equation}

\end{proof}

\begin{theorem}
    The following are equivalent
    \begin{enumerate}
        \item[(1)] $\nmat$ is invertible for any choice of $m\times m$ positive semidefinite $\tx,\ty,\tz$ satisfying $\tx+\ty+\tz=\id_m$
        \item[(2)] For any positive semidefinite $n\times n$ matrices $\hx,\hy,\hz$, 
        \begin{equation}
            \px \hx+\py \hy+\pz \hz=0
            \label{ps_condition}
        \end{equation}
        implies that $\hx=\hy=\hz=0$
        \item[(3)] There exists an invertible matrix $W$ such that 
        \begin{equation}
            W\pi_q + (W\pi_q)^\dagger >0,\qquad q=x,y,z
            \label{w_eq}
        \end{equation}
    \end{enumerate}
\end{theorem}
\begin{proof}
    \phantom{}\\$(1)\implies (2)$: Assume there exists nonzero $\hx,\hy,\hz\geq 0$ that satisfy \eqref{ps_condition} and let $\Omega=\sum_i e_i\otimes e_i$ where $\{e_i\}$ form an $n$-dimensional orthonormal basis. Then $(K\otimes \id_n)\Omega=(\id_n\otimes K^T)\Omega$, so we have
    \begin{equation}
        \Big(\sum_{q}h_q^T\otimes \pi_q\Big)\Omega = \id_n\otimes\Big(\sum_{q}\pi_q h_q\Big)\Omega=0.
        \label{singular}
    \end{equation}
    Now set $S=\hx^T+\hy^T+\hz^T\geq0$ and let $\Pi_{\ker S}$ be the projection onto its kernel. Define $\nmat$ using
    \begin{gather*}
        \tx=S^{-1/2}\hx^T S^{-1/2}+\Pi_{\ker S},\\
        \ty=S^{-1/2}\hy^T S^{-1/2},\qquad
        \tz=S^{-1/2}\hz^T S^{-1/2},
    \end{gather*}
    which are positive semidefinite and sum to the identity. From \eqref{singular} we have 
    \begin{equation}
        \nmat(S^{1/2}\otimes\id)\Omega=(S^{-1/2}\otimes\id)\Big(\sum_{q}h_q^T\otimes \pi_q\Big)\Omega=0,
    \end{equation}
    and since $(S^{1/2}\otimes\id)\Omega$ is nonzero, we conclude that $\nmat$ is non-invertible. 
    
    \noindent$(2)\implies (3)$: The set
    \begin{equation}
        \mathcal{K}=\Big\{\sum_q \pi_q h_q\Big| \hx,\hy,\hz\geq 0,\ \Tr(\hx+\hy+\hz)=1\Big\}
    \end{equation}
    is compact and convex, and by assumption $0\notin \mathcal{K}$. Let $W$ be the operator in $\mathcal{K}$ with minimum Frobenius norm $\norm{M}_F=\sqrt{\Tr(M^\dagger M)}$, and let $f(M)=\frac{1}{2}\Tr(W^\dagger M + M^\dagger W)$. For $H\in\mathcal{K}$, convexity gives
    \begin{align}
        \norm{W}_F^2
        &\leq \norm{tH+(1-t)W}_F^2 \nonumber\\
        &=(1-t)^2\norm{W}_F^2 + 2t(1-t)f(H) + t^2\norm{H}_F^2
    \end{align}
    for every $0\leq t\leq 1$. Letting $t\rightarrow 0^+$ this implies that 
    \begin{equation}
        f(H)\geq \norm{W}_F^2
    \end{equation}
    for every $H\in\mathcal{K}$. In particular, $\pi_q |v\>\<v|\in\mathcal{K}$ for any unit vector $|v\>$, implying
    \begin{equation}
        f\big(\pi_q |v\>\<v|\big)=\<v|\frac{1}{2}\big(W\pi_q+(W\pi_q)^\dagger\big)|v\> \geq \norm{W}_F^2 > 0,
    \end{equation}
    so \eqref{w_eq} is satisfied. 
    
    \noindent$(3)\implies (1)$: Let $\mu$ be defined as in \eqref{mu_def}. 
    Then 
    \begin{equation}
        \frac{1}{2}\big[(\id_m\otimes W)\nmat + \nmat^\dagger (\id_m\otimes W)^\dagger\big]\geq \mu\id.
    \end{equation}
    In particular, from Cauchy-Schwarz we have
    \begin{align}
        \norm{v}\norm{(\id_m\otimes W)\nmat v}
        &\geq \operatorname{Re}\<v|(\id_m\otimes W)\nmat|v\>\nonumber\\
        &\geq \mu\norm{v}^2,
    \end{align}
    so $\norm{\nmat v}\geq \mu\norm{v}/\norm{W}$. The spectrum of $\nmat$ is bounded away from zero, implying that $\nmat$ is injective and therefore invertible since $\nmat$ is finite-dimensional.
\end{proof}

\section{Rationality of $\alpha(\pa,\pb,\pc)$}
\label{app:rationality}
In this appendix, we show that the Wess-Zumino term 
\begin{equation}
    \alpha(\pa,\pb,\pc)=-\frac{1}{24\pi}\int_\Delta\Tr[(\tilde g^{-1}d\tilde g)^{\wedge 3}]
    \label{alpha_app}
\end{equation}
is a rational multiple of $2\pi$ when the permutations satisfy the following ``interacting 3-reality" condition:
\\\noindent For each face $F$ defined by a three element subset $\{\px,\py,\pz\}\subset \{\pa,\pb,\pc,\id\}$, there exists signed permutation matrices $U_F$ and $V_F$ such that 
\begin{equation}
    U_F \pi_q V_F^T= \pi_q^T,\qquad q=x,y,z.
    \label{interacting_rc}
\end{equation}

Define the map $r_F(x)=(U_F x V_F^T)^T$, which preserves all points in $F$ due to \eqref{interacting_rc}. Note that under this transformation we have $\tilde g^{-1}d\tilde g \mapsto O (\tilde g^{-1}d\tilde g)^T O^{-1}$, with $O=U(\tilde g^T)^{-1}$, giving for the integrand in \eqref{alpha_app}
\begin{align}
    \Tr[(\tilde g^{-1}d\tilde g)^{\wedge 3}]
    &\mapsto \Tr[(O (\tilde g^{-1}d\tilde g)^T O^{-1})^{\wedge 3}]\nonumber\\
    &=\Tr[((\tilde g^{-1}d\tilde g)^T)^{\wedge 3}]\nonumber\\
    &=-\Tr[(\tilde g^{-1}d\tilde g)^{\wedge 3}].
\end{align}
Viewing this integrand as the pullback of a differential form $\lambda$ on $\gln$, so that  $-\frac{1}{24\pi}\Tr[(\tilde g^{-1}d\tilde g)^{\wedge 3}] = \tilde g^*\lambda$, this implies that
\begin{align}
    \alpha_{r_F}(\pa,\pb,\pc)\equiv\int_{(r_F\circ\tilde g)(\Delta)}\lambda 
    &= -\int_{\tilde g(\Delta)}\lambda\nonumber\\
    &=-\alpha(\pa,\pb,\pc),
\end{align}
where $(r_F\circ\tilde g)(\Delta)$ and $\tilde g(\Delta)$ are tetrahedra in $\gln$ that share the face $F$. 

Let $K$ be the group generated by $\{r_F\}$ where $F$ ranges over the four different faces of $\{\pa,\pb,\pc,\id\}$. This is a finite group since the $U_F,V_F$ are signed permutation matrices, and we denote its size by $|K|$. The above arguments define a $\mathbbm{Z}_2$ grading of $K$ via 
\begin{equation}
    \alpha_k(\pa,\pb,\pc)=\chi(k)\alpha(\pa,\pb,\pc)\qquad \chi(k)=\pm 1.
    \label{alphak}
\end{equation}
In particular, we have 
\begin{equation}
    \alpha_{k\circ r_F}(\pa,\pb,\pc)=-\alpha_{k}(\pa,\pb,\pc),
\end{equation}
so $\chi(k\circ r_F)=-\chi(k)$. 

Now define the singular chain $Z$ in $\gln$ by 
\begin{equation}
    Z=\sum_{k\in K}\chi(k) [(k\circ\tilde g)(\Delta)]. 
\end{equation}
From the above considerations, each face in $(k\circ\tilde g)(\Delta)$ is shared by another element in the sum with opposite sign, namely $(k\circ r_F\circ \tilde g)(\Delta)$. Every face therefore appears an even number of times, implying that $\partial Z=0$, i.e. it is a cycle. 
The normalization of $\lambda$ is such that it integrates to an integer multiple of $2\pi$ over any cycle in $\gln$ \cite{moroianu2025}, so we have 
\begin{equation}
    2\pi m=\int_{Z}\lambda=\sum_{k\in K} \chi(k) \alpha_k(\pa,\pb,\pc)
    =|K|\alpha(\pa,\pb,\pc)
\end{equation}
for some $m\in\mathbbm{Z}$. We therefore see that $\alpha(\pa,\pb,\pc)$ is indeed a rational multiple of $2\pi$ when \eqref{interacting_rc} is satisfied. 

\section{Details for the smooth result}
\subsection{Invertibility of $\rmf$}
\label{app:invertibility}
Let $f:\mathbbm{R}^2\rightarrow\gln$ be a bounded function satisfying $\norm{\nabla f}\leq 1/l$, and let 
\begin{equation}
    M_f=\sum_{\r\in\Lambda} |\r\>\<\r|\otimes f(\r).
\end{equation}
We show in this appendix that $\rmf$ is boundedly invertible for any quasidiagonal projector $P$ satisfying Eq.~\eqref{quasidiagonal_p} if $l\lambda\gg \xi^3$, where $\lambda>0$ is the minimum singular value of $f$, i.e.
\begin{equation}
    \norm{f(\r)v}\geq \lambda \norm{v} \quad\forall \r\in\Lambda.
\end{equation}

Recall the notation $\pn=P\otimes\id_n$. Since $\rmf$ is the identity on $\operatorname{Ran}(\id-\pn)$, we only need to show that $\rmf$ is bounded from below on $\operatorname{Ran}\pn$. Let $v\in\operatorname{Ran} \pn$ be a unit vector. Then since $\pn$ is a projector we have
\begin{align}
    \norm{\rmf v}^2&=\norm{\pn \mf v}^2 \nonumber\\
    &=\norm{\mf v}^2-\norm{(\id-\pn)\mf v}^2 \nonumber\\
    &=\norm{\mf v}^2-\norm{[\mf,\pn] v}^2\nonumber\\
    &\geq \lambda^2-\norm{[\mf,\pn]}^2.
    \label{mv_inequality}
\end{align}
From Eq.\eqref{quasidiagonal_p} and the fact that the derivative of $f$ is bounded by $1/l$, we have
\begin{align}
    \norm{[\mf,\pn]_{jk}}&=|P_{jk}|\norm{f(j)-f(k)}\nonumber\\
    &\leq \Big(be^{-|j-k|/\xi}\Big) \frac{|j-k|}{l}.
\end{align}
We therefore find that 
\begin{equation}
    \norm{[\mf,\pn]}\leq \frac{b}{l} \Big(\sup_{j\in\Lambda} \sum_{k\in\Lambda}|j-k|e^{-|j-k|/\xi}\Big)\equiv\frac{b'\xi^3}{l}
\end{equation}
for some $b'\sim O(b)\sim O(1)$. Inserting this into \eqref{mv_inequality}, we see that $\norm{\rmf v}$ is indeed bounded from below if $l\lambda>b'\xi^3$. We can also use the same arguments to bound $\norm{(\rmf)^\dagger v}$ from below as well, implying that $\rmf$ is both injective and surjective. 
We therefore conclude that $\rmf$ is boundedly invertible, with $\norm{(\rmf)^{-1}}\leq 1/\sqrt{\lambda^2-(b'\xi^3/l)^2}$.

\subsection{Deriving Eq.~\eqref{patch_approx}}
\label{app:2_order}
In this appendix we derive Eq.~\eqref{patch_approx}. As discussed in the main text, we do this by expanding $M_t$ according to the Taylor series expansion of $F$ about $\ro$. Let $\drt$ be the corrections to $\rmft$ near $\r=\ro$:
\begin{align}
    \drt
    &=\rmft-\rp{\id_\Lambda\otimes F(\ro,t)}\nonumber\\
    &=PXP\otimes \partial_x F + PYP\otimes \partial_y F \nonumber\\
    &\quad+ PXYP\otimes\partial_x\partial_y F + \dots
\end{align}
with $F$ evaluated at $(\ro,t)$. From Eq.\eqref{derivative_bound} we have $\norm{\drt}\lesssim O(s/l)$ on the patch $\Pi_{\ro}$. Using the identity $\delta X^{-1}= -X^{-1} \delta X X^{-1}$ we expand $(\rmf)^{-1}$ in powers of $\drt$ about $\rp{\id_\Lambda\otimes F(\ro,t)}\equiv\Tilde{F}$:
\begin{align}
    (\rmft)^{-1}
    &=\Tilde{F}^{-1} - \Tilde{F}^{-1}\Delta\Tilde{F}^{-1}+(\Tilde{F}^{-1}\Delta)^2\Tilde{F}^{-1} - \dots\nonumber\\
    &=\sum_{k=0}^{\infty} (-1)^k(\Tilde{F}^{-1}\Delta)^k\Tilde{F}^{-1},
\end{align}
where each term is of order $O((\frac{s}{l})^k(\frac{1}{\lambda})^{k+1})$ on $\Pi_{\ro}$. 
Expanding $M_t$ similarly in powers of $\drt$, we therefore have to zeroth order
\begin{equation}
    M_t^{(0)}=\Tilde{F}^{-1}\partial_t \Tilde{F}=P\otimes F^{-1}\partial_t F,
\end{equation}
to first order
\begin{equation}
    M_t^{(1)}=-\Tilde{F}^{-1}\Delta\Tilde{F}^{-1}\partial_t\Tilde{F} + \Tilde{F}^{-1}\partial_t \Delta
\end{equation}
and to second order
\begin{equation}
    M_t^{(2)}=\Tilde{F}^{-1}\Delta\Tilde{F}^{-1}\Delta\Tilde{F}^{-1}\partial_t\Tilde{F}-\Tilde{F}^{-1}\Delta\Tilde{F}^{-1}\partial_t \Delta.
    \label{2_order}
\end{equation}

We now compute $i\operatorname{Im}\tr M_t=\frac{1}{2}\tr(M_t-M_t^\dagger)$. Since $F$ is real, we have to zeroth order in $\drt$
\begin{align}
    \tr (M_t^{(0)}-M_t^\dagger\phantom{}^{(0)})
    &=\tr (P) \Tr(F^{-1}\partial_t F-(F^T)^{-1}\partial_t F^T)\nonumber\\
    &=\tr (P) \Tr(A_t-A_t^T)=0,
\end{align}
where $A_q=F^{-1}\partial_q F$ as in the main text. For first order, we have
\begin{align}
    \tr M_t^{(1)}
    =&\tr (PXP) \Tr(A_{xt}-A_xA_t) \nonumber\\
    &+ \tr (PYP) \Tr(A_{yt}-A_yA_t) \nonumber\\
    &+ \tr (PXYP) \Tr(A_{xyt}-A_{xy}A_t) + \dots
\end{align}
Every term is of the form $\tr (H)\Tr (R)$, with $H$ Hermitian and $R$ real, so we again find that 
\begin{equation}
    \tr (M_t^{(1)}-M_t^\dagger\phantom{}^{(1)})=0.
\end{equation}

The first nonzero contribution to $i\operatorname{Im}\tr M_t$ therefore comes from \eqref{2_order}. It is given by the ``non-commuting" terms that involve both $PXP$ and $PYP$, with 
\[
\begin{aligned}
i\operatorname{Im}\operatorname{tr}_{\mathbf r_0} M_t^{(2)}
={}&\frac12\operatorname{tr}_{\mathbf r_0}[PXP,PYP]\\
&\times\operatorname{Tr}\big([A_x,A_y]A_t+A_yA_{xt}-A_xA_{yt}\big),
\end{aligned}
\]
up to terms that are at least third order in spatial derivatives of \(F\). Here, \(A_{qt}=F^{-1}\partial_q\partial_t F\). Notice that the last two terms can be written as a total spatial derivative. Indeed, using the identity \(\partial_p A_q=A_{pq}-A_pA_q\), we find that
\[
\operatorname{Tr}(A_yA_{xt}-A_xA_{yt})
=\partial_x\operatorname{Tr}(A_yA_t)-\partial_y\operatorname{Tr}(A_xA_t).
\]


\end{appendix}

\bibliography{replica_probe}
\end{document}